\documentclass[12pt,a4paper,english]{article}
\usepackage{mathptmx,courier,helvet,float,textcomp,setspace,geometry,array,cite,babel}
\usepackage{graphics,fancybox,fancyhdr,wrapfig,soul}
\usepackage[T1]{fontenc}
\usepackage[utf8]{inputenc}
\usepackage[final]{pdfpages}
\usepackage{fix-cm,amsmath}
\usepackage{textcomp}
\usepackage{wasysym}
\usepackage{fontawesome5}
\usepackage{multirow}
\makeatletter

\newcommand{\address}[1]{\vspace{-1.5em}\begin{center} #1 \end{center}\begin{large}\end{large}}
\begin{document}

\pagestyle{plain}
\pagenumbering{arabic}

\title{\textbf{\large Highly Flexible Klarite SERS Tape for Ultra-Sensitive Molecular Sensing and Trace-level Polystyrene Nanoplastic Detection}}

\author{\small{Kirti Singh\textsuperscript{1}, Riya Rojra\textsuperscript{1}, Anindita Das\textsuperscript{2},} \small{Rakesh S. Moirangthem\textsuperscript{3} and P. M. Sarun\textsuperscript{1,}\thanks{Corresponding Author
(E--mail:sarun@iitism.ac.in, Tel: +91--326--2235887.)
} }} 
\date{\small \today}
\maketitle
\address{\small \textsuperscript{1}Functional Ceramics Laboratory, Department of Physics, Indian Institute of Technology (Indian School of Mines), Dhanbad -- 826004, Jharkhand, INDIA.}
\address{\small 
\textsuperscript{2}Raman \& SEM Group, Institute of Water Chemistry, Department of Chemistry, School of Natural Sciences, Technical University of Munich, Lichtenbergstra\ss e 4,  D-85748, Garching, GERMANY.}
\address{\small 
\textsuperscript{3}Nanophotonics Lab, Department of Physics, Manipur University, Imphal -- 795003, Manipur, INDIA.
}

\doublespacing

\begin{abstract}\singlespacing

The development of flexible, highly sensitive surface-enhanced Raman scattering (SERS) platforms is critical for real-world, on-site molecular sensing; however, achieving high reproducibility alongside ultra-low detection limits remains a challenge. Herein, we report the fabrication of a flexible Klarite SERS tape featuring a well-ordered array of inverted pyramidal nanocavities on a flexible adhesive polymer substrate (Scotch tape) via soft lithography. The bimetallic nanostructured tape exhibits exceptional SERS performance, achieving an ultra-low limit of detection (LOD) of 7.42$ \times $10$^{-18}$ M for Rhodamine 6G, with a remarkable analytical enhancement factor (EF) of $\sim$9.8$ \times $10$^{13}$. Structural characterization confirms the precise replication of nanostructures from the Si master template to the Scotch tape with sharp apexes and consistent periodicity. Wettability modulation arising from nanoscale structuring enhances analyte confinement within plasmonic hotspots. Finite-element simulations confirm that the electromagnetic field is strongly confined at the sharp cavity apex and further intensified in the nanogap between the polystyrene nanosphere and the cavity, elucidating the origin of the enhancement. Mechanical investigations reveal that the SERS tape maintains its spectral integrity under extreme bending configurations, with compressive strain further intensifying localized hotspots through nanogap modulation. Beyond molecular probes, the practical utility of Klarite SERS tape is demonstrated by trace-level detection of 500 nm polystyrene nanoplastics with an LOD of 25 \textmu g/mL. This tape-based SERS platform combines structural precision with mechanical resilience, offering a scalable, user-friendly approach to advanced environmental monitoring and forensic analysis.  
 
\textbf{PACS} :  
\end{abstract}

\newpage

\section{Introduction}
Undoubtedly, the introduction of plastics has conferred substantial societal advantages owing to their inherent versatility, lightweight composition, durability, and economic affordability. Consequently, the proliferation of plastic products has reached unprecedented levels over the past few decades \cite{asari2026behavior, zhang2026revealing}. Nevertheless, attributes that render plastics essential also facilitate their persistence within ecological systems, where they progressively disintegrate into microplastics (MPs) and nanoplastics (NPs) \cite{mikac2023surface, zhang2021understanding}. Considering their pervasive presence, enduring nature, and potentially irreversible consequences, there exists an urgent need to fundamentally reevaluate our interactions with plastics. Alarmingly, it is estimated that each person consumes over 39 K -- 52 K MPs particles annually through ingestion or inhalation \cite{enyoh2023plastic} and that they are consequently found in excess in vital organs such as the heart \cite{simonato2026impact}, lungs \cite{widjaja2026breathing}, blood \cite{sarabia2026isolation}, and even human excreta \cite{schwabl2019detection}. MPs undergo further degradation through mechanical abrasion, photodegradation, and biodegradation, ultimately forming NPs that can permeate biological membranes and can readily translocate across various tissues \cite{walczak2015bioavailability}. Consequently, they pose substantially greater toxicological risks, as they can bioaccumulate and disrupt metabolism, growth, reproduction, feeding, oxidative balance, antioxidative capabilities, and neurological and immunological functions; moreover, inhaled airborne NPs can penetrate the pulmonary epithelial barrier \cite{di2026microplastics,luo2023detection,song2021microparticles,gigault2021nanoplastics}. Therefore, the development of a rapid, straightforward, and effective methodology for detecting plastics, particularly NPs, is of paramount importance, as they are increasingly perceived as a novel threat to human health.

At present, various methodologies have been reported for the detection of NPs, encompassing infrared absorption spectroscopy (IRAS), Raman spectroscopy (RS), pyrolysis gas chromatography/mass spectrometry (GC-MS), liquid chromatography/mass spectrometry (LC-MS), electron microscopy, fluorescence microscopy, and dynamic light scattering (DLS) \cite{de2025analytical,morioka2024quantification,li2024identification,chang2024quantitative,hasager2024development,su2022steam,molenaar2021nanoplastic}. Chromatographic methods are particularly common for analysing environmental samples due to their exceptional sensitivity. However, the need for extensive sample pretreatment, along with the complexity, significant expense, and limited portability of the corresponding instrumentation, restricts their utility for \textit{in-situ} field applications \cite{de2025analytical,morioka2024quantification,li2024identification,chang2024quantitative}. Conversely, electron microscopy is not portable, and fluorescence/DLS lacks chemical specificity \cite{su2022steam,molenaar2021nanoplastic}. Although IRAS and RS are the most readily applicable to miniaturization for remote sensing, they typically exhibit insufficient sensitivity to detect trace NPs concentrations \cite{li2024identification,molenaar2021nanoplastic}. Specifically, RS is particularly limited by the inherent inefficiency of inelastic photon scattering. Surface-enhanced Raman spectroscopy (SERS) addresses the weak sensitivity of conventional Raman spectroscopy techniques by employing a plasmonically active substrate that amplifies the interaction of the incident light with the target molecules \cite{chang2024quantitative}. Such a SERS substrate functions as both a receiving antenna that focuses incident light onto the molecules and a transmitting antenna that enhances and reradiates the inelastically scattered light into the far field \cite{luo2023detection}.

In this context, 3D plasmonic nanostructures (NSs) are highly efficient SERS substrates due to their ability to generate a higher density of electromagnetic hotspots within the confocal volume of laser, enabling superior light-matter interactions compared to 2D platforms \cite{liu2017silica}. The excitation of localized surface plasmon resonance (LSPR) generates intense localized electric fields that amplify the Raman signals from nearby analytes \cite{hossain2009surface, gabudean2011localized}. This ultrasensitive detection is governed by two primary mechanisms: the dominant electromagnetic mechanism, which primarily depends on the substrate's physical morphology and nanogap dimensions, and the chemical mechanism, which involves analyte-specific charge-transfer interactions \cite{gabudean2011localized, sitjar2019ag}. Collectively, these mechanisms govern the overall performance of SERS substrates and enable highly sensitive detection of trace analytes.

Building on these enhancement mechanisms, SERS substrate design emphasizes the engineering of NSs with meticulously controlled geometries to maximize hotspot density and uniformity \cite{shinki2022daily}. Various nanofabrication methods, including ion-beam patterning, wet chemical etching, self-assembly, and electron-beam lithography (EBL), have been utilized \cite{sarkar2020dependence,roy2017annealing,yang2017self,abu2008surface} [27-30]. Among these, EBL enables highly reproducible NSs with precise geometrical control, which is imperative for maximizing plasmonic performance. EBL-fabricated NSs, such as Klarite, utilize the lightning rod effect at sharp tips and narrow gaps to concentrate electromagnetic energy into highly localized hotspots \cite{sitjar2019ag,tahir2019klarite,tian2014surface,guerrini2012molecularly}. However, efficiently collecting analytes from the irregular surface of a rigid substrate remains challenging. Consequently, flexible matrices including paper, polymers, cotton, and adhesive tapes are gaining interest for SERS substrate development due to their adaptability to diverse target surface geometries \cite{xu2026development,liu2026photo,xu2026flexible,mujahidah6144754flexible}.

Building upon this growing interest in adaptable SERS substrates, we present a Flexible Klarite-patterned SERS tape featuring inverted pyramidal nanocavities coated with Ag/Au bimetallic layers for the label-free detection of environmental pollutants and chemical residues. This platform is fabricated using thermal nanoimprinting lithography (T-NIL) on hot-melt adhesive (HMA)-coated Scotch tape via a single-step polydimethylsiloxane (PDMS) replica molding process. This methodology facilitates the development of a cost-effective, reproducible, and mechanically robust flexible SERS platform that combines lithographic precision with the practical advantages of adhesive tapes. The performance of the fabricated Klarite SERS tape is validated through quantitative SERS analysis using Rhodamine 6G (Rd6G), demonstrating ultra-low detection limits and high signal reproducibility. Furthermore, the practical efficacy of the fabricated SERS substrate is evaluated by detecting polystyrene (PS) NPs, highlighting its potential for environmental monitoring \cite{molenaar2021nanoplastic}.

Chromatographic methods are particularly common for analysing environmental samples due to their exceptional sensitivity. However, the need for extensive sample pretreatment, along with the complexity, significant expense, and limited portability of the corresponding instrumentation, restricts their utility for \textit{in-situ} field applications \cite{de2025analytical,morioka2024quantification,li2024identification,chang2024quantitative}. Conversely, electron microscopy is not portable, and fluorescence/DLS lacks chemical specificity \cite{su2022steam,molenaar2021nanoplastic}. Although IRAS and RS are the most readily applicable to miniaturization for remote sensing, they typically exhibit insufficient sensitivity to detect trace NPs concentrations \cite{li2024identification,molenaar2021nanoplastic}. Specifically, RS is particularly limited by the inherent inefficiency of inelastic photon scattering. Surface-enhanced Raman spectroscopy (SERS) addresses the weak sensitivity of conventional Raman spectroscopy techniques by employing a plasmonically active substrate that amplifies the interaction of the incident light with the target molecules \cite{chang2024quantitative}. Such a SERS substrate functions as both a receiving antenna that focuses incident light onto the molecules and a transmitting antenna that enhances and reradiates the inelastically scattered light into the far field \cite{luo2023detection}.

In this context, 3D plasmonic nanostructures (NSs) are highly efficient SERS substrates due to their ability to generate a higher density of electromagnetic hotspots within the confocal volume of laser, enabling superior light-matter interactions compared to 2D platforms \cite{liu2017silica}. The excitation of localized surface plasmon resonance (LSPR) generates intense localized electric fields that amplify the Raman signals from nearby analytes \cite{hossain2009surface, gabudean2011localized}. This ultrasensitive detection is governed by two primary mechanisms: the dominant electromagnetic mechanism, which primarily depends on the substrate's physical morphology and nanogap dimensions, and the chemical mechanism, which involves analyte-specific charge-transfer interactions \cite{gabudean2011localized, sitjar2019ag}. Collectively, these mechanisms govern the overall performance of SERS substrates and enable highly sensitive detection of trace analytes.

Building on these enhancement mechanisms, SERS substrate design emphasizes the engineering of NSs with meticulously controlled geometries to maximize hotspot density and uniformity \cite{shinki2022daily}. Various nanofabrication methods, including ion-beam patterning, wet chemical etching, self-assembly, and electron-beam lithography (EBL), have been utilized \cite{sarkar2020dependence,roy2017annealing,yang2017self,abu2008surface} [27-30]. Among these, EBL enables highly reproducible NSs with precise geometrical control, which is imperative for maximizing plasmonic performance. EBL-fabricated NSs, such as Klarite, utilize the lightning rod effect at sharp tips and narrow gaps to concentrate electromagnetic energy into highly localized hotspots \cite{sitjar2019ag,tahir2019klarite,tian2014surface,guerrini2012molecularly}. However, efficiently collecting analytes from the irregular surface of a rigid substrate remains challenging. Consequently, flexible matrices including paper, polymers, cotton, and adhesive tapes are gaining interest for SERS substrate development due to their adaptability to diverse target surface geometries \cite{xu2026development,liu2026photo,xu2026flexible,mujahidah6144754flexible}.

Building upon this growing interest in adaptable SERS substrates, we present a Flexible Klarite-patterned SERS tape featuring inverted pyramidal nanocavities coated with Ag/Au bimetallic layers for the label-free detection of environmental pollutants and chemical residues. This platform is fabricated using thermal nanoimprinting lithography (T-NIL) on hot-melt adhesive (HMA)-coated Scotch tape via a single-step polydimethylsiloxane (PDMS) replica molding process. This methodology facilitates the development of a cost-effective, reproducible, and mechanically robust flexible SERS platform that combines lithographic precision with the practical advantages of adhesive tapes. The performance of the fabricated Klarite SERS tape is validated through quantitative SERS analysis using Rhodamine 6G (Rd6G), demonstrating ultra-low detection limits and high signal reproducibility. Furthermore, the practical efficacy of the fabricated SERS substrate is evaluated by detecting polystyrene (PS) NPs, highlighting its potential for environmental monitoring.

\section{Experimental details}

\subsection*{Fabrication of SERS tape substrate}
\begin{figure}[H]
\centering
  \includegraphics[width=1.0\textwidth]{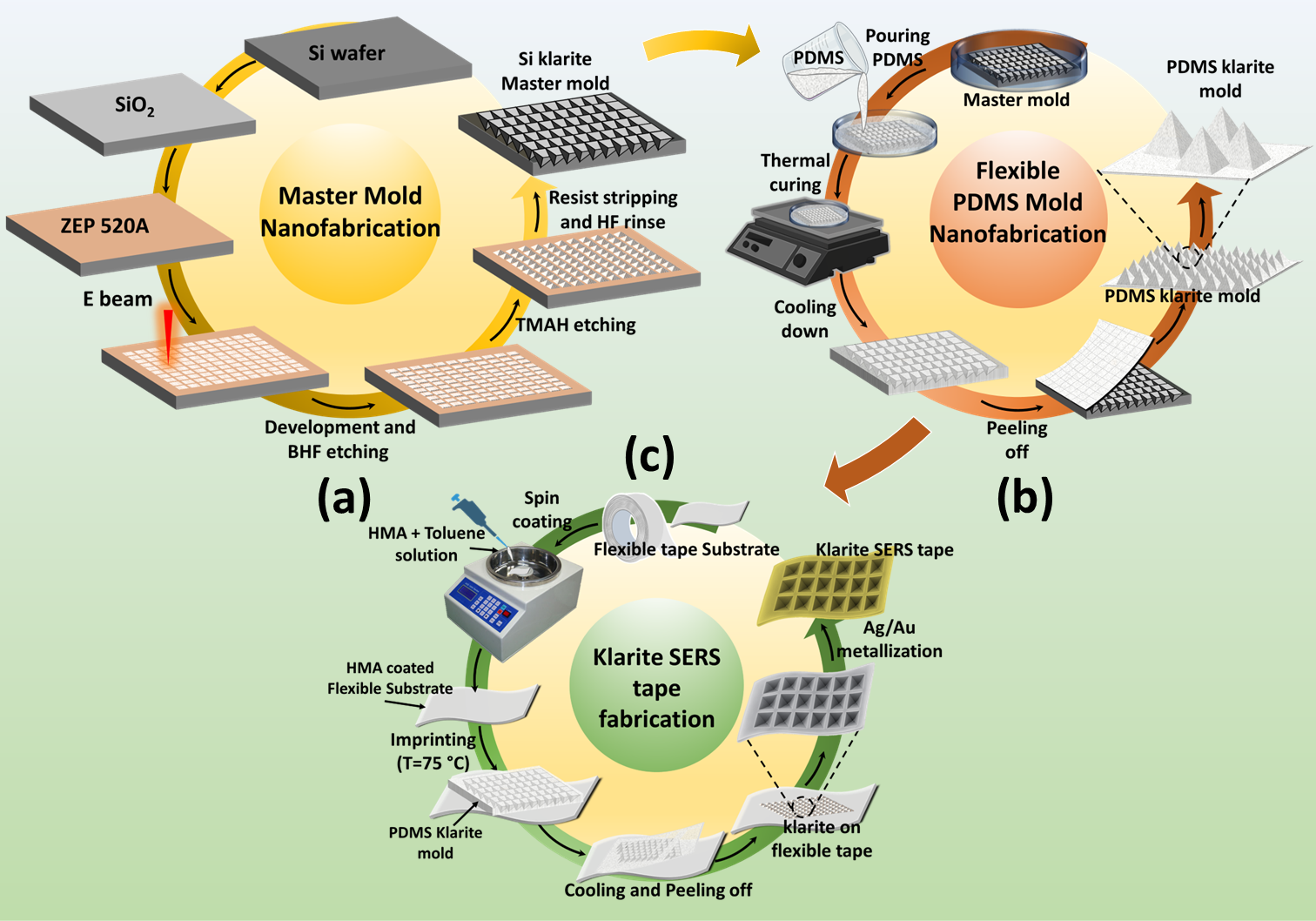}
\caption{Schematic illustration of the stepwise fabrication: (a) Si Klarite master mold via EBL; (b) Polymeric PDMS mold; (c) Klarite SERS tape via soft lithography.}
 \label{fig:schematic}
\end{figure}

\textbf{Fabrication of Si Klarite master mold:} The Si Klarite master mold was fabricated following a previously reported protocol with minor modifications in the structural geometry and periodicity (Figure~\ref{fig:schematic}(a)) \cite{das2023wearable}. Initially, a silicon wafer was cleaned using the standard Radio Corporation of America (RCA) procedure, followed by the deposition of an approximately 230 nm thick silicon oxide (SiO$_{2}$) layer using a custom-built wet oxidation furnace. A 300 nm thick ZEP 520 \AA\ photoresist layer was then spin-coated onto the oxidized wafer and baked at 180 \textcelsius\  for 10 minutes EBL was performed at an acceleration voltage of 20 kV, with a 10 \textmu m aperture size and a 10 mm working distance, using an exposure dose of 50 \textmu C.cm$^{-2}$ to define nano-square (1250 nm $ \times $ 1250 nm) arrays arranged in a zigzag periodic pattern over a 1.5 mm$^{2}$ area. The exposed regions were developed for 5-6 minutes in ZED-N50 developer, followed by O\textsubscript{2} plasma etching (40 sccm flow rate, 100 W power, 1 minute) to remove residual resist. A post-exposure bake at 90 \textcelsius\  for 1 minute was performed to improve the adhesion of the unexposed resist. Next, for isotropic etching of the SiO$_{2}$ layer, the developed wafer was dipped in buffered hydrofluoric acid (5:1 BHF) for 2 minutes to expose the Si in the patterned area for further processing. Finally, anisotropic etching of silicon was carried out in a 25 \% aqueous tetramethylammonium hydroxide (TMAH) solution at 90 \textcelsius\  for 1 minute 45 s, resulting in the formation of the Si Klarite master mold by etching along the (111) Si plane.

\textbf{Fabrication of PDMS mold:} Owing to the physical characteristics of Polydimethylsiloxane (PDMS), such as optical transparency added with ease of patterning and suitable mechanical properties (low modulus, $\sim$145 kPa; high elasticity, up to $\sim$200 \% strain at break), PDMS offers soft and complete replication without any damage to the Si Klarite master mold \cite{lee2003solvent}. The fabrication of a polymeric PDMS mold from the Si Klarite master mold is shown in Figure~\ref{fig:schematic} (b). PDMS mold was prepared using an elastomer kit consisting of a prepolymer base and a crosslinking curing agent. The prepolymer base and curing agent were mixed in a 10:1 weight ratio. The mixture was poured onto the Si Klarite master mold and degassed under low vacuum for approximately one hour to remove trapped air. Both Si Klarite and the PDMS mixture were then heated at 80 \textcelsius\ for 2 h to achieve complete cross-linking, thereby yielding the required mechanical stiffness. After curing, the PDMS layer was carefully peeled away from the master template, producing a negative replica of the Klarite, i.e., nanopyramids with no significant defects. The obtained flexible PDMS mold was $\sim$1.24 \textpm 0.01 mm thick and could be reused in multiple replication cycles without adhesion issues. The PDMS-based replica structure was used as a master mold for the remainder of the fabrication. In this way, the Si template can be used only once at the beginning and is not involved in the subsequent multistep sequential molding process.

\textbf{Fabrication of Klarite SERS tape:} The step-by-step fabrication process is illustrated in Figure~\ref{fig:schematic} (c). Initially, Scotch Magic Tape was cut into small rectangular pieces. 0.2 g of hot-melt adhesive (HMA) glue sticks were dissolved in 10 ml of toluene and subsequently spin-coated onto rectangular pieces of Scotch tape. The HMA solution was applied as a coating to improve the imprint fidelity, quality, and long-term stability of the fabricated micro- and nanostructures. Scotch Magic Tape consists of a cellulose acetate backing with an acrylic pressure-sensitive adhesive that exhibits limited thermal deformability and strong viscoelastic recovery. The directly imprinted structures on its surface tend to relax and disappear quickly. The HMA layer, being thermoplastic, softens under heat and pressure during imprinting, allowing improved flow and greater conformity to the mold. Upon cooling, it solidifies and retains the imprinted features, thereby preventing relaxation and ensuring long-term structural stability of the patterns. The thermal nanoimprinting lithography (TNIL) approach was utilized to fabricate the SERS tape substrate. First, a PDMS mold with the negative replica of the Si Klarite master mold was prepared as described previously. The PDMS mold was then pressed onto the HMA-coated Scotch tape at 75 \textcelsius\  for 30 minutes. The imprinting temperature was carefully selected near the softening range of the thermoplastic HMA layer to enable sufficient polymer flow without exceeding the thermal stability limit of the Scotch tape backing. At this temperature, the softened HMA conformed closely to the nanostructured features of the PDMS mold under applied pressure. Upon cooling, the HMA solidified, effectively preserving the replicated nanostructures with high fidelity and long-term stability on the flexible Scotch tape substrate. After removal of the PDMS mold, an array of inverted pyramidal nanostructures was successfully imprinted onto the Scotch tape surface. Then, a 45 nm silver film, followed by a 5 nm gold overlayer, was deposited onto the imprinted Scotch tape surface via e-beam evaporation to complete fabrication of the Klarite SERS tape substrate. The deposited ultrathin gold layer not only protects the silver from oxidation but also provides a hybrid plasmonic effect, enhancing SERS activity. Surface characterization confirmed that the replicated nanostructure arrays remained intact, exhibiting no significant physical defects or distortions. This single-step TNIL approach provides a simple, cost-effective, and time-efficient route to fabricate multiple Klarite SERS tape substrates using a single PDMS mold, while maintaining excellent mold durability and pattern reproducibility.

\subsection*{Materials and Instrumentation}

One side polished p-type Si <100> wafer with resistivity of 4-7 $\Omega$.cm, zeon electron beam positive-tone resist (ZEP 520A) and ZED-N50 developer from ZEON specialty materials, Inc. U.S.A., 25 \% aqueous tetramethyl ammonium (TMAH) and buffered hydrofluoric acid (5:1 BHF) from Alfa Aesar, resist remover Xylene, acetone, and isopropyl alcohol (IPA) from Merck, trimethylchlorosilane (TMCS) from Tokyo Chemical Industry (T.C.I.) were used. Polydimethylsiloxane was purchased from Kevin Electrochem (Sylgard 184, a silicone elastomer). 3M Scotch Magic Tape was purchased from online retailer Amazon, and transparent hot-melt glue sticks were obtained from a nearby department store. Rhodamine 6G dye from Sigma-Aldrich, Polystyrene latex microsphere (0.5 micron) from Alfa Aesar, and toluene from Actylis were used. Gold of 24 Caratage and silver with a purity of 99.9 \% were purchased from a commercial source, Tanishq. Milli-Q deionized (DI) water was obtained using a Merck Millipore system with an 18.2 M$\Omega$ cm resistivity and used throughout the experiment.

The morphological structures of the substrates were determined using a field-emission scanning electron microscope (FE-SEM Sigma 300, Germany) and an atomic force microscope (Park system, XE-Series, South Korea). SERS analysis was performed using a LabRAM HR-UV-Open instrument (HORIBA Scientific, France) equipped with excitation lasers at 532 nm and 785 nm and a 50$ \times $ objective lens (0.5 NA). Measurements were carried out at 0.1 \% and 3.2 \% laser power, with a 3-second acquisition time for 2 accumulations. Thin metal films were deposited using a vacuum coating unit (Model-BC-300, Hind High Vacuum Company (P) Ltd., Bengaluru, India). Mechanical bending tests were carried out using a custom-designed bending model fabricated in-house with a 3D printer (Ender-3 V2, Creality). Apex Acam series (S/N ACAMNSC 24) was used for contact angle measurement. A spin coating system (spinNXG-P1) was used for polymeric coating. An ellipsometer from Sentech Germany was used to measure the thicknesses of deposited SiO$_{2}$ and resist on a Si wafer. Plasma asher from Excel instruments Mumbai was used to remove the residue resist layer, RAITH 150. Two Electron beam lithography (EBL) unit for pattern writing, and custom-built thermal nanoimprinting lithography (NIL) units were used for the molding process.

\subsection*{Sample Preparation for quantitative SERS analysis}

Rd6G was used as a model chemical analyte to evaluate the SERS performance of the fabricated SERS tape substrate. A stock solution of Rd6G at 10 mM was prepared. The stock solution was diluted with DI water to a concentration range of 10$^{-3}$ to 10$^{-19}$ M.  A 2 \textmu L aliquot of Rd6G solution was deposited onto SERS tape and dried under ambient conditions. A 532 nm diode laser with 0.1 \% power was used as the excitation source to acquire all SERS spectra over a 3 s of acquisition time. The total number of acquisitions was 2. A 50X objective lens with a numerical aperture (NA) of 0.5 was used to illuminate the nanostructured pattern area, yielding a laser spot of 1.33 \textmu m$^2$ on the SERS tape. The signals were recorded from multiple locations on the substrate to ensure reproducibility and signal uniformity. Also, the normal Raman spectra of the bulk powder and the Rd6G solution at 10$^{-3}$ M were collected by drop-casting 2 \textmu L onto a bare Si substrate, a glass slide, and a metal-coated scotch tape as a reference.

\subsection*{Sample Preparation for SERS Application}

The Klarite SERS tape substrates were also used to detect 0.5-micron polystyrene (PS) nanospheres. A volume of 2 \textmu l of PS at different concentrations of (20-750 \textmu g/mL) in dH$_{2}$O was deposited onto the Klarite SERS tape, followed by drying them under ambient conditions before a Raman measurement was taken using a 532 nm laser at 3.2 \% power, with a 3 second exposure time for 2 requisitions, using the 50X (0.5 NA) objective lens. Also, the normal Raman spectrum of the PS (750 \textmu g/mL) solution was collected by drop-casting 2 \textmu L onto a bare Si substrate as a reference. SERS spectra were collected from different locations of the substrate to ensure signal homogeneity and reproducibility.

\section{Results and discussion}

\subsection*{Structural Characterization of Klarite SERS tape:}
\begin{figure}[H]
\centering
  \includegraphics[width=1.0\textwidth]{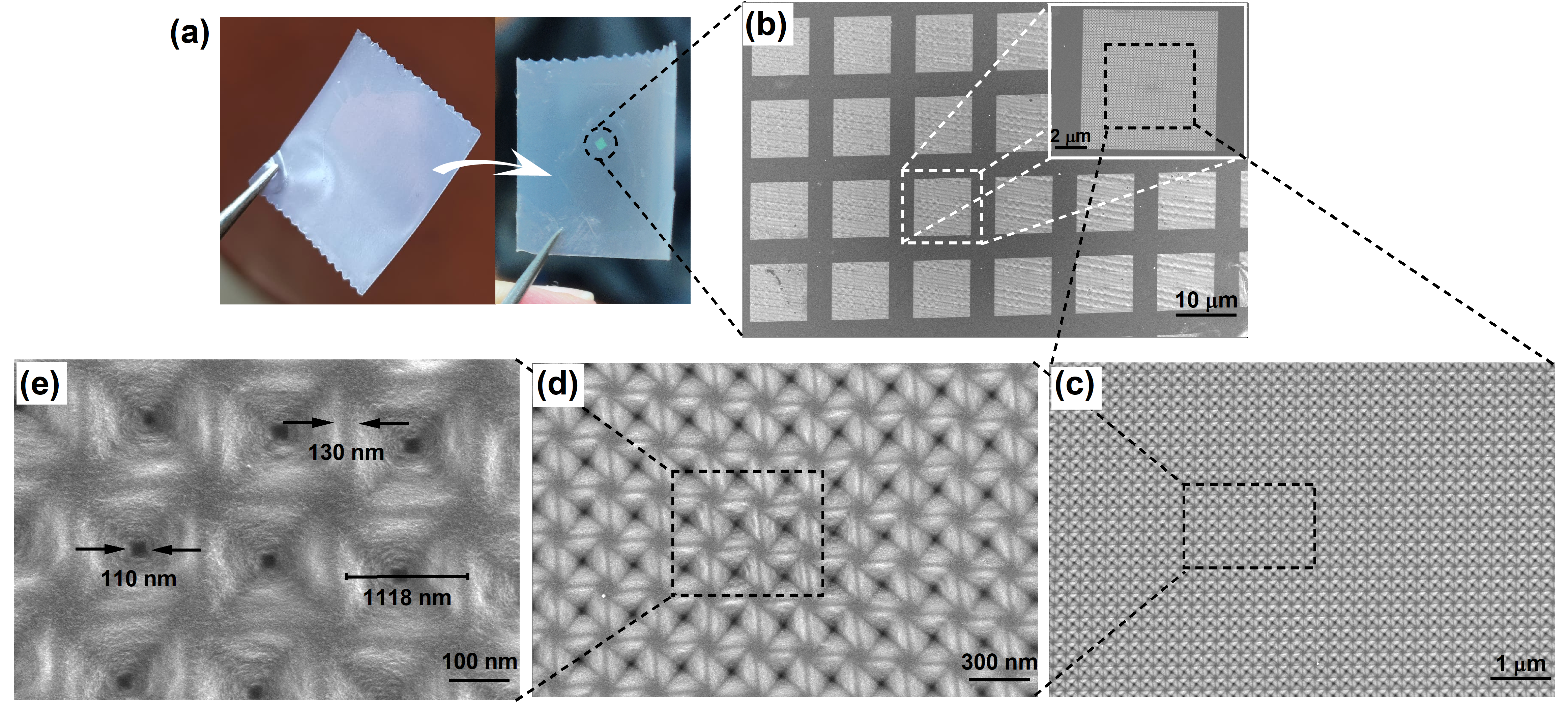}
\caption{(a) Optical image of scotch tape before and after the replication process; (b,c) Top-view FESEM of inverted pyramidal nanocavities on scotch tape; (d,e) Magnified FESEM view of inverted pyramidal nanocavities on scotch tape with structural measurement.}
 \label{fig:fesem}
\end{figure}

The surface morphology and nanostructural features of Klarite SERS tape were systematically investigated using field-emission scanning electron microscopy (FESEM).  As shown in Figure~\ref{fig:fesem}, optical and FESEM images show the successful replication of inverted nanoscale cavities on the tape using a polymeric PDMS mold. Figure~\ref{fig:fesem} (a) shows the substrate before and after the replication of the nanostructure. Figure~\ref{fig:fesem} (b,c) shows a well-ordered and perfectly fabricated inverted nanopyramid array over a large area, with the structures well-shaped and featuring sharp tips. Each nanoklarite exhibits a clearly distinguishable central depression surrounded by slanted sidewalls. The apex diameter of individual nanoklarite is measured to be approximately 110 nm, with an adjacent inter-nanoklarite spacing of about 130 nm, while the lateral dimension corresponding to the base of the nanoklarite is about 1118 nm, as shown in Figure~\ref{fig:fesem} (d,e). Thus, our proposed optimized methodology can be used to generate uniform arrays of nanoklarite over a flexible substrate.

\begin{figure}[H]
\centering
  \includegraphics[width=1.0\textwidth]{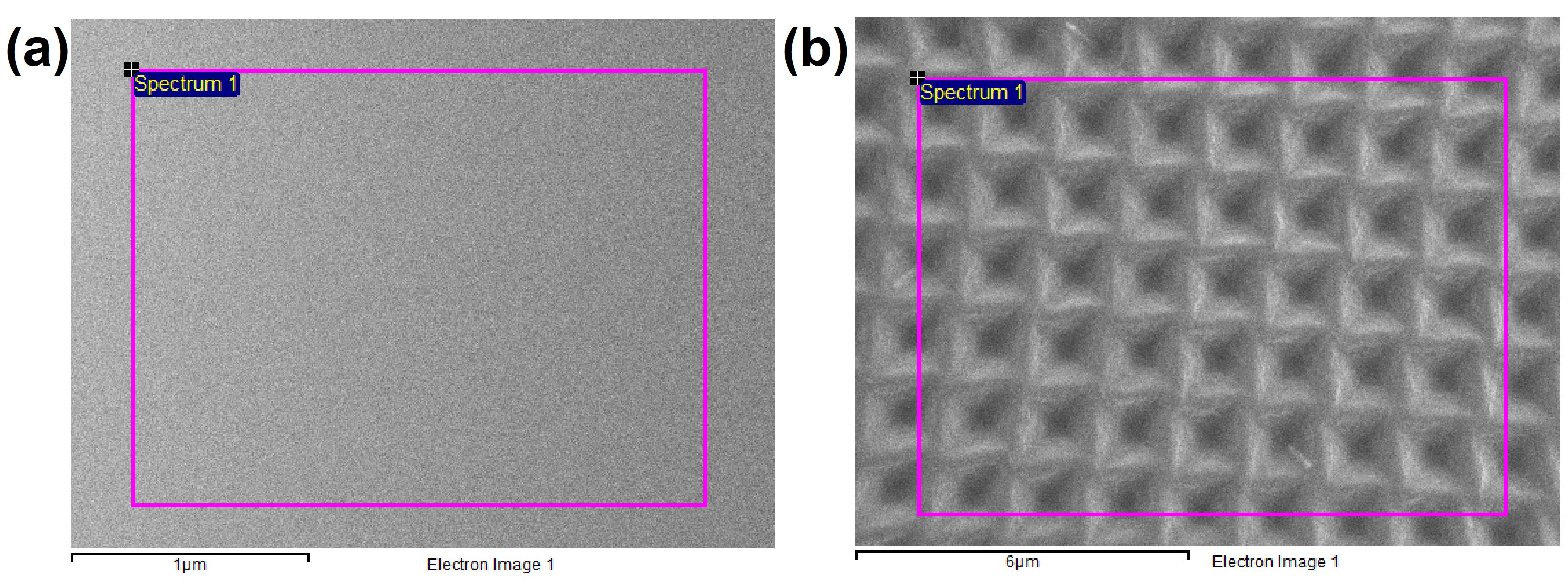}
\caption{Electron images of (a) Pristine scotch tape; (b) HMA-modified with inverted pyramidal nanocavities scotch tape showing the roughness before and after the nanostructure replication process}
 \label{fig:s1}
\end{figure}

\begin{figure}[H]
\centering
  \includegraphics[width=1.0\textwidth]{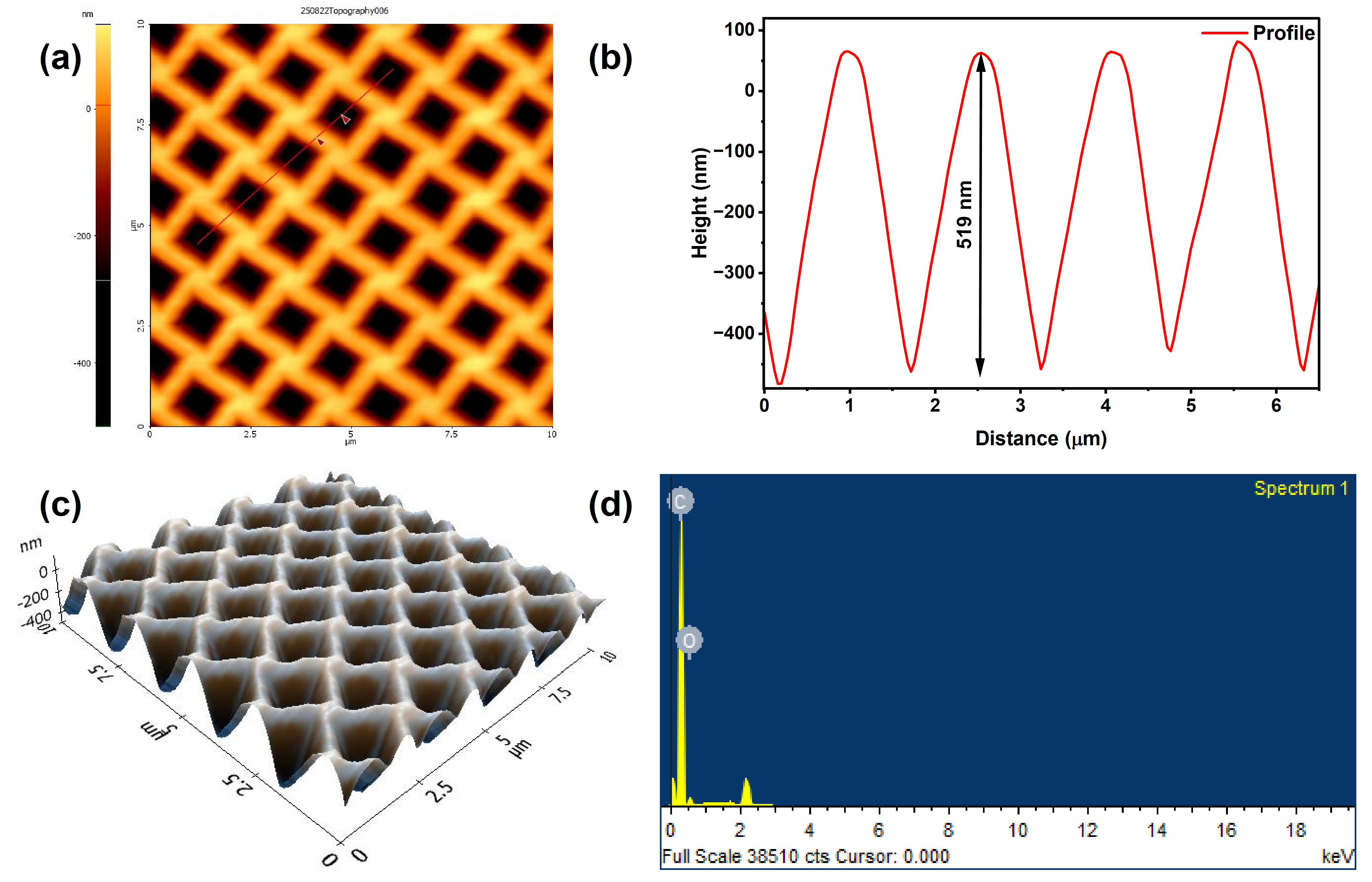}
\caption{2D AFM topography of inverted pyramidal nanocavities on scotch tape (scan area: 10$ \times $10 \textmu m$^{2}$); (c) Corresponding line profile of topography along the marked line in (a); (d,e) Corresponding 3D AFM micrograph of (a); (d) EDX spectra of pristine scotch tape.}
 \label{fig:afm}
\end{figure}

The surface morphology was also investigated by using atomic force microscopy (AFM) to obtain detailed information on the vertical dimension and structural uniformity of the fabricated substrate. Figure~\ref{fig:afm} (a) shows a 2D AFM image of the Klarite SERS tape substrate over a 10$ \times $10 \textmu m$^{2}$ scanned area, indicating good large-area structural homogeneity. The corresponding line profile [Figure~\ref{fig:afm} (b)] extracted along the marked direction shows regular, repeating height variations, confirming the presence of a long-range periodic array of nanoklarite over the analyzed substrate. Figure~\ref{fig:afm} (c) shows that the measured peak-to-valley height variation was found to be around 519 nm, and the lateral distance between successive height maxima obtained from the line scan was around 1.5 \textmu m. Hence, both FESEM and AFM analyses provide evidence regarding the regularity and uniformity of nanostructures over the entire patterned area. The elemental composition of the fabricated Klarite SERS tape substrate was analyzed by SEM-EDX, as shown in Figure~\ref{fig:afm}(d), where the spectrum is dominated by carbon and oxygen peaks, confirming the polymeric composition of the deposited adhesive layer and the tape.
 
\subsection*{Wettability measurement:}
\begin{figure}[H]
\centering
  \includegraphics[width=1.0\textwidth]{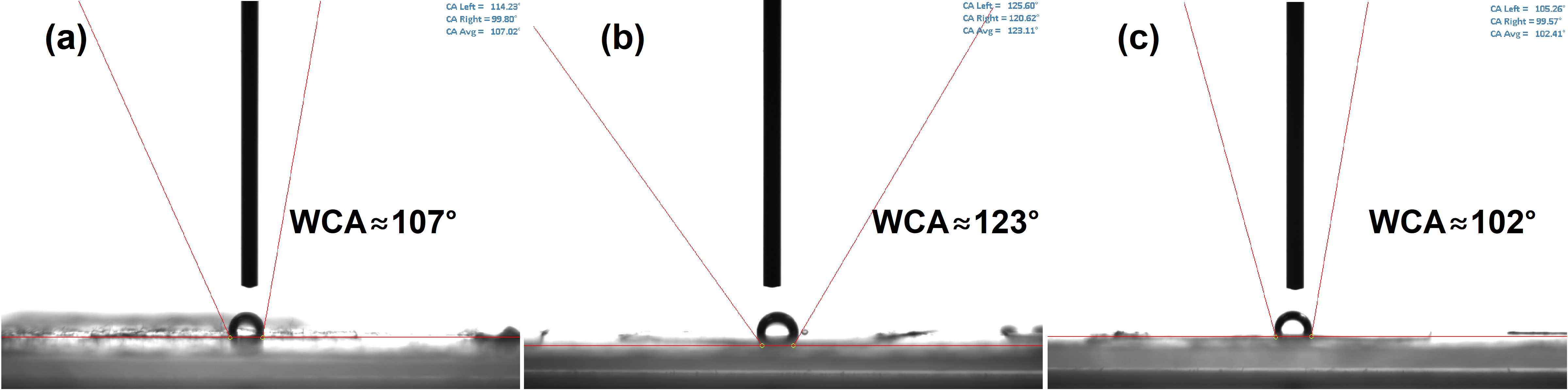}
\caption{Contact angle measurement results against water: (a) Pristine scotch tape; (b) HMA-modified with inverted pyramidal nanocavities scotch tape; (c) Klarite SERS tape.}
 \label{fig:wet}
\end{figure}

Figure~\ref{fig:wet} demonstrates the equilibrium water contact angle (WCA) of a 1 \textmu L DI water droplet dispensed onto the substrates. The contact angle influences how effectively a liquid sample wets the surface, which is crucial for concentrating analytes in the hot spots for the SERS detection zone. The pristine tape substrate has an average contact angle of 107\textdegree\   (Figure~\ref{fig:wet} a), indicating its intrinsic hydrophobicity. This hydrophobicity arises primarily from the polymeric backing and adhesive chemistry of the tape. After spin-coating the HMA solution and transferring the Klarite nanostructure to the tape, the contact angle of the resulting substrate increased to 123\textdegree\  (Figure~\ref{fig:wet} b), demonstrating the enhanced hydrophobicity of the substrate. This increase can be attributed to the combined effects of HMA-modified surface chemistry and the introduction of surface roughness through nanostructuring. According to the Cassie-Baxter wetting model, surface roughness enhances the surface's intrinsic wettability by trapping air beneath the water droplet, thereby increasing the contact angle and reducing the effective solid-liquid contact area \cite{farazin2019wettability}. Compared with the contact angles of the pristine tape and the HMA-coated nano-patterned tape, the contact angle of the Klarite SERS tape decreased to 102\textdegree. This reduction in contact angle indicates a partial transition to the Wenzel wetting state, in which the introduction of metallic layers alters the surface energy of the substrate and partially masks the underlying HMA chemistry \cite{farazin2019wettability}. Additionally, metal deposition smooths nanoscale features, hence increasing the solid-liquid contact area. In summary, variations in average WCA arise from nanoscale changes in surface morphology (Figure~\ref{fig:s1}) and chemical modifications to the substrate surface.

\subsection*{SERS performance of Klarite SERS tape: }
\begin{figure}[H]
\centering
  \includegraphics[width=1.0\textwidth]{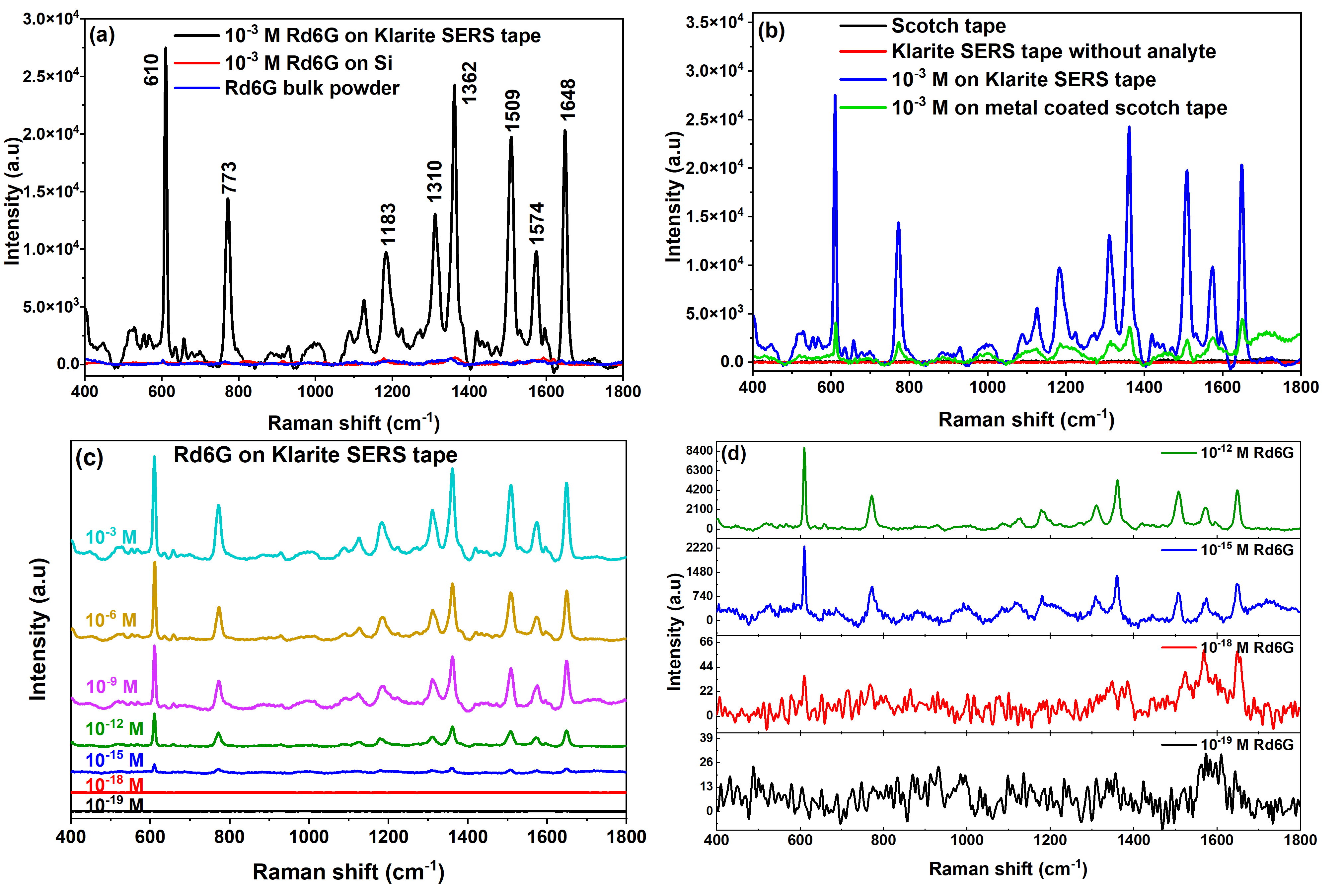}
\caption{(a) Raman and SERS spectra of Rd6G collected from bare Si substrate, solid powder, and Klarite SERS tape showing the enhancement; (b) Raman response of Scotch tape under various conditions to evaluate background contribution and plasmonic enhancement effect; (c) Quantitative SERS analysis of Rd6G on Klarite SERS tape showing the minimum detected Atto molar concentration; (d) Clear, visible, and distinguishable characteristic peaks of Rd6G molecule in 1 aM concentration.}
 \label{fig:raman}
\end{figure}

\begin{figure}[H]
\centering
  \includegraphics[width=1.0\textwidth]{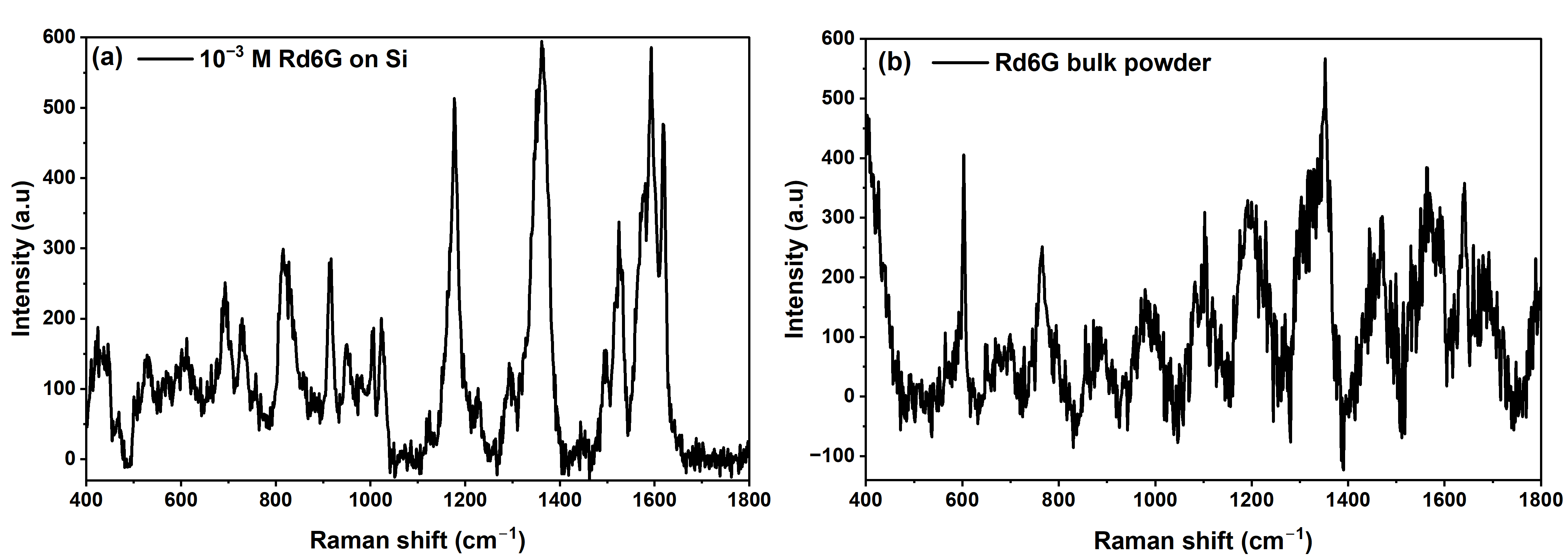}\\
  \includegraphics[width=0.50\textwidth]{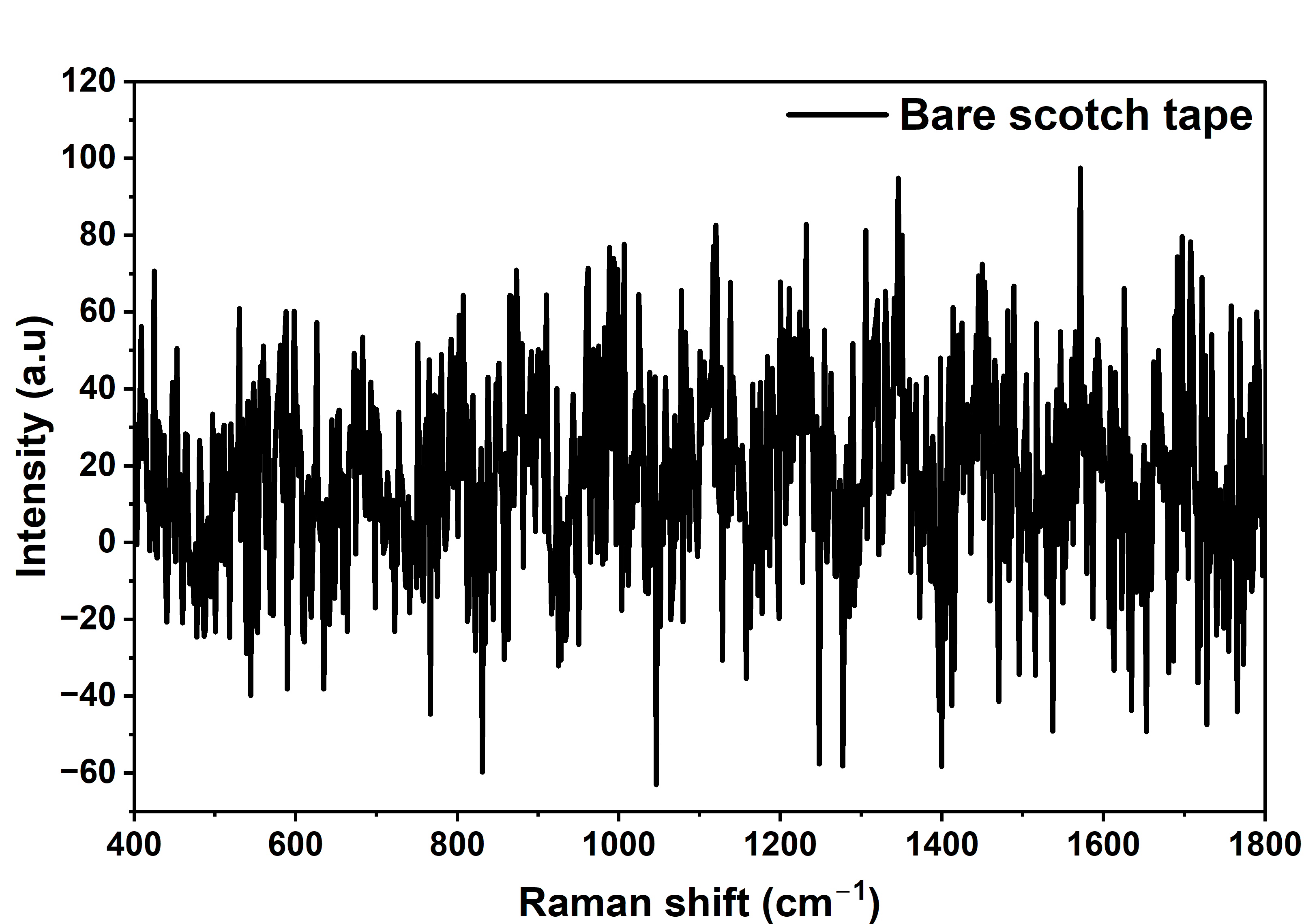}
\caption{Raman spectrum of (a) 1mM Rd6G on bare Si substrate; (b) Powder Rd6G on bare glass slide and (c) Pristine scotch tape.}
 \label{fig:s2}
\end{figure}

SERS performance of the fabricated substrate was evaluated using Rhodamine 6G (Rd6G) as a model Raman probe. Rd6G molecules were deposited on a silicon wafer (non-SERS reference substrate) and on Klarite SERS tape. Figure~\ref{fig:raman} (a) compares the Raman spectra of Rd6G powder, 10$^{-3}$ M Rd6G on the bare Si with the SERS spectrum of 10$^{-3}$ M Rd6G on Klarite SERS tape. A pronounced enhancement of the characteristic Rd6G peaks is observed on Klarite SERS tape, whereas only weak Raman signals are detected on the bare Si substrate and powder sample [Figure~\ref{fig:s2} (a,b)]. The characteristic Rd6G peaks at 610, 773, 1183, 1310, 1362, 1509, 1574, and 1648 cm$^{-1}$ are clearly identified in the Raman and SERS spectra of all the samples \cite{liu2017silica, shinki2022daily}. The vibrational assignments attributed to these particular Raman frequencies are provided in Table~\ref{tab:band}.

\begin{table}[H]
  \centering
  \begin{tabular}{cl}
    \hline\hline
      Raman Shift cm$^{-1}$  & Band Assignment \cite{wen2026flexible,song2026micron}\\\hline    
      610  & C--C--C ring   in-plane bending in xanthene/phenyl rings \\
      773  & C--H   out-of-plane bending\\
      1183 & C--H   in-plane bending in xanthene ring\\
      1310 & hybrid mode  (xanthene/phenyl rings and NHC\textsubscript{2}H\textsubscript{5} group)\\
      1362 & C--C   stretching in xanthene ring\\
      1509 & C--C   stretching in xanthene ring\\
      1574 & C--C   stretching in phenyl ring\\
      1648 & C--C   stretching in xanthene ring\\
    \hline
  \end{tabular}
  \caption{The assigned vibrational modes in SERS spectra of Rd6G.}
  \label{tab:band}
\end{table}

Figure~\ref{fig:raman} (b) examines the Raman response of Scotch tape under various conditions to evaluate background contribution and plasmonic enhancement effects. No characteristic Rd6G peaks were observed on bare scotch tape or Klarite SERS tape without analyte (Rd6G), confirming that the substrate does not exhibit Rd6G Raman bands and does not produce false-positive signals. With the analyte (Rd6G at 1 mM), the bimetallic-coated scotch tape exhibited characteristic Rd6G peaks due to the plasmonic properties of the metallic layers. Notably, a significantly stronger and more pronounced enhancement of the Rd6G peaks was observed on the Klarite SERS tape. This enhancement is primarily attributed to the formation of highly localized electromagnetic hotspots arising from plasmonic coupling between closely spaced inverted pyramidal nanocavities and at the metal-substrate interfaces, which promotes strong interparticle plasmon coupling and consequently amplifies the SERS signals \cite{sitjar2019ag,tahir2019klarite,xu2020surface}. 

Further, Figure~\ref{fig:raman} (c) presents the SERS spectra of Rd6G recorded at different concentrations (10$^{3}$ to 10$^{18}$ M), which demonstrate a clear concentration-dependent decrease in Raman intensity while preserving the molecular fingerprint features. Notably, the intensity of Rd6G Raman bands progressively diminished as the concentration decreased; however, several distinct enhanced peaks remained detectable even at an extremely low concentration of 10$^{18}$ M, demonstrating the ultra-sensitive detection capability of the fabricated SERS tape.

The magnified spectra in Figure~\ref{fig:raman} (d) further confirmed reliable detection at trace levels, suggesting a practical limit of detection of around 10$^{-18}$ M under the present experimental conditions. Even at this concentration, Rd6G peaks remained clearly distinguishable, including those at 610 cm$^{-1}$ (C--C--C in-plane bending of xanthene ring), 773 cm$^{-1}$ (C--H out-of-plane bending), as well as 1574 cm$^{-1}$ and 1648 cm$^{-1}$ corresponding to the aromatic C-C stretching vibrations. The persistence of these distinct molecular fingerprints confirmed true analyte detection rather than background artifacts \cite{wen2026flexible,song2026micron}. The Raman spectrum of bare scotch tape was recorded under identical SERS conditions, as shown in Figure~\ref{fig:s2} (c), and showed only noise, with no discernible polymer bands. Similarly, at 10$^{-19}$ M concentration, the Rd6G signal intensity decreased to a level comparable to the spectral background of the bare substrate, and the characteristic Rd6G peaks became indistinguishable from the intrinsic Raman features of the scotch tape substrate. As the analyte concentration decreased, the spectral profile increasingly reflected the substrate response rather than the molecular fingerprint of Rd6G.

The enhancement factor (EF) was calculated using the formula to quantitatively evaluate the SERS performance of the Klarite SERS tape, 
\begin{equation}
 EF = (I_{S}/N_{S})/(I_{R}/N_{R})
 \label{eq:EF}
\end{equation}
where $N_{S}$ and $N_{R}$ represent the number of adsorbed Rd6G probe molecules contributing to the SERS signal from the Klarite SERS tape and the normal Raman signals from the Si substrate, respectively. $I_{S}$ and $I_{R}$ are the corresponding SERS and normal Raman intensities of a specific vibrational band \cite{xu2020surface}.

The SERS enhancement factor is calculated by comparing the SERS signal of adsorbed Rd6G on the Klarite SERS tape substrate and the Raman signal of Rd6G.  The normal Raman and SERS spectra were recorded under 532 nm laser excitation. Samples for normal Raman measurements were prepared by drop-coating a 2 \textmu L aqueous solution of Rd6G (10$^{-3}$ M) onto a bare silicon substrate, which was then dried at room temperature. After solvent evaporation, the Rd6G formed a circular deposit approximately 2.6 mm in diameter.

Samples for SERS measurements were prepared by drop-coating a 2 \textmu L aqueous solution of Rd6G (10$^{-18}$ M) onto the Klarite SERS tape substrate, then drying at room temperature. Due to the high friction at the solid-liquid interface, after solvent evaporation, Rd6G formed a circular deposit with a diameter of approximately 1.6 mm. The average surface coverage was calculated to be 60 molecules/cm$^{2}$. Thus, the average occupied area per Rd6G molecule was approximately 1.7 $\times$ 10$^{-2}$ cm$^{2}$. The average occupied area per molecule was obviously larger than the maximum surface area per molecule (approximately 10$^{-14}$ cm$^{2}$) \cite{arbeloa,masum}. So, we can infer that the deposited film of Rd6G was a monolayer.

The SERS enhancement factor (EF) \cite{feng} was estimated by using the following equation,
\begin{equation}
 EF=\left(\frac{I_{SERS}/N_{SERS}}{I_{Raman}/N_{Raman}}\right)
\end{equation}
where $N_{SERS}$ and $N_{Raman}$ are the number of adsorbed Rd6G probe molecules contributing to the SERS signal from the Klarite SERS tape substrate and normal Raman signals from the Si substrate, respectively. $I_{SERS}$ and $I_{Raman}$ are the corresponding SERS and normal Raman intensities of a specific vibrational band. Since the adsorbed Rd6G molecules on the SERS substrate formed a monolayer in our experiment, the above $EF$ equation can be rewritten as follows:
\begin{equation}
 EF=\frac{I_{SERS}}{(A  \times \frac{M_{SERS}}{S_{SERS}})}  \times  \frac{(A  \times  \frac{M_{Raman}}{S_{Raman}} )}{I_{Raman}} = \frac{(I_{SERS}  \times  S_{SERS}  \times  M_{Raman})}{(I_{Raman}  \times  S_{Raman}  \times  M_{SERS} )}
\end{equation}
where $M_{SERS}$ and $M_{Raman}$ are the numbers of Rd6G molecules deposited on the SERS and Si substrates, respectively. The $S_{SERS}$ and $S_{Raman}$ are the geometrical areas of the Rd6G film. A is the laser spot area. Since SERS and Raman spectra were measured at the same incident angle. Therefore, the laser spot area for SERS is the same as that for normal Raman. The representative band at 610 cm$^{-1}$ due to C-C ring in-plane bending in xanthene/phenyl rings was selected to calculate $EF$. SERS signal intensity at 610 cm$^{-1}$ is 36.1929 counts, and normal Raman signal intensity at 610 cm$^{-1}$ is 139.352 counts. SSERS and SRaman are 0.02 and 0.053 cm$^{2}$. The analytically calculated $EF$ was approximately 9.8$ \times $10$^{13}$.

\begin{figure}[H]
\centering
  \includegraphics[width=0.75\textwidth]{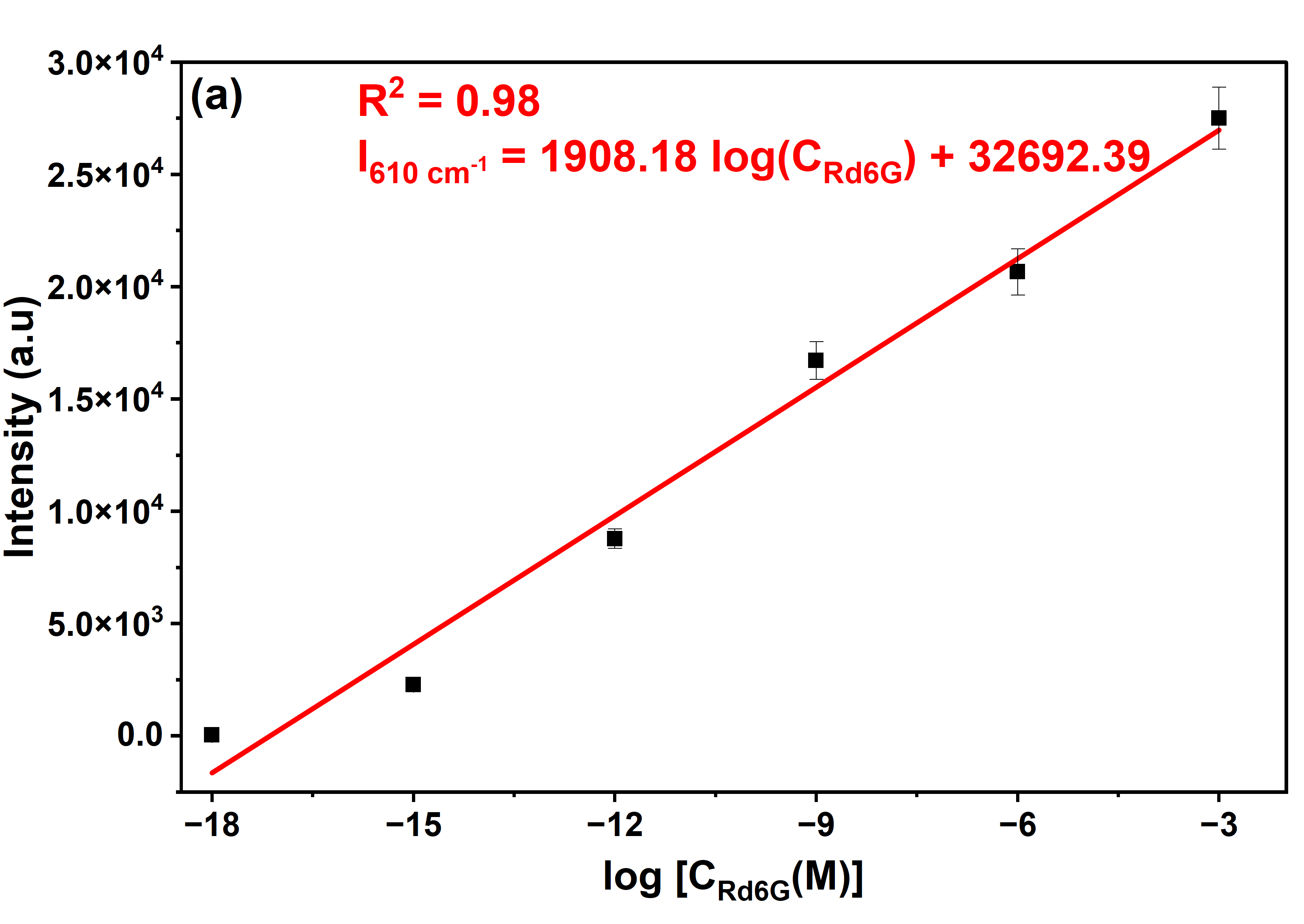}
\caption{Calibration curve for the 610 cm$^{-1}$ characteristic peak of Rd6G molecule corresponding to the minimum detected concentration}
 \label{fig:s4}
\end{figure}

Three replicates of blank samples were assessed in order to determine the signal limit intensity ($I_{lim}$) through the application of a specified relation:
\begin{equation}
 I_{lim}=I_{mean}+3 \times SD_{blank}
\end{equation}
Substituting the $I_{lim}$ value into the fitting equation of the calibration curves of the Rd6G analyte for the 610 cm$^{-1}$ peak intensity allowed for the determination of the concentration corresponding to the Limit of Detection (LOD).
The obtained numerical result for parameter $I_{lim}$ for the Klarite SERS tape was recorded as 5.832, subsequently employed in the linear regression model, represented as $I_{610cm^{-1}} = 1908.18\, \log \,\text{C}_{\text{Rd6G}} + 32692.39$ [Fig.~                                                                                                                                                                                                                                                                                                                                                                                                                                                                                                                                                                                                                                                                                                                                                                                                                                                                                                                                      \ref{fig:s4}].

Within the concentration range of 10$^{-3}$ M to 10$^{-18}$ M, the SERS intensity of Rd6G exhibited a linear relationship with concentration.
This strong linear relationship indicates the reliable calibration and quantification capability of the substrate. The limit of detection (LOD) for Rd6G was determined to be 7.42$ \times $10$^{-18}$ M. These findings demonstrate that the Klarite SERS tape exhibits excellent sensitivity and a wide detection range, attributed to the closely packed inverted pyramidal nanocavities forming a periodically ordered array of nanostructures.

\begin{figure}[H]
\centering
  \includegraphics[width=1.0\textwidth]{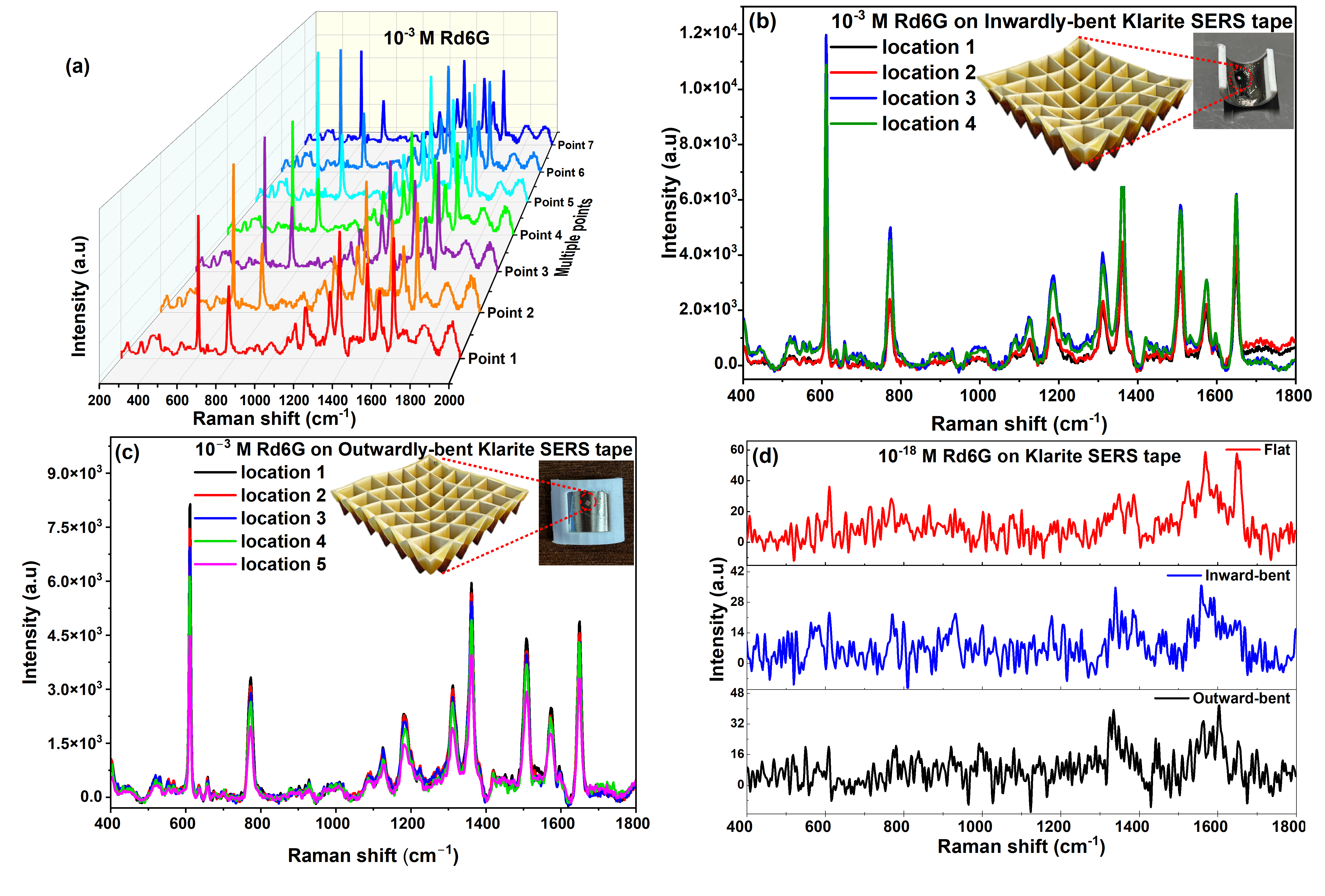}
\caption{(a) Uniform reproducibility of SERS signals of 10$^{-3}$ M Rd6G at different locations on Klarite SERS tape; (b, c) Flexibility evaluation of Klarite SERS tape in inward bending and outward bending mode; (d) SERS spectra of minimum detected Rd6G concentration under different configurations, with clearly distinguishable vibrational modes.}
 \label{fig:flex}
\end{figure}

Uniform and reproducible Raman signals are critical for enhancing SERS activity and expanding the practical applications of SERS-based detection. We evaluated the homogeneity of the substrate by acquiring SERS spectra from multiple randomly selected locations on the same sample. Figure~\ref{fig:flex} (a) presents the SERS spectra of Rd6G (10$^{-3}$ M) collected from different positions on the Klarite SERS tape substrate under identical experimental conditions. All spectra exhibited strong Raman intensities with no significant variation in the SERS signal. These results indicate that the Klarite SERS tape demonstrates good spatial homogeneity.

\begin{figure}[H]
\centering
  \includegraphics[width=0.99\textwidth]{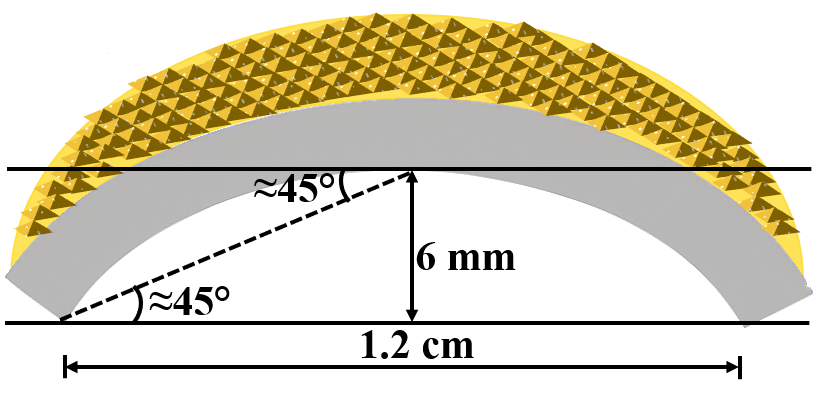}
\caption{Schematic of a custom-designed 3D-printed holder for bending test.}
 \label{fig:s5}
\end{figure}

In addition to SERS performance, a custom-designed 3D-printed holder [insets of Figure~\ref{fig:flex} (b) and (c)] was used to examine the influence of bending on the SERS performance of Klarite SERS tape. 
The  parameters of the holder design are provided in the Figure~\ref{fig:s5}. The fabricated substrate was mounted onto the curved section of the holder, which provided a controlled bending geometry while keeping the active region accessible for laser excitation and signal collection.

Figure~\ref{fig:flex} (b, c) shows the SERS response of 10$^{-3}$ M Rd6G obtained under inward bending and outward bending ($\approx$ 45\textdegree ) configurations, allowing for a direct evaluation of mechanical effects on signal intensity. The Rd6G peaks in the inward bending configuration were more intense than those in the outward bending configuration. Compressive strain reduced the effective nanogap distance, thereby intensifying the density of electromagnetic hot spots and significantly enhancing Raman signals \cite{wang2016strain}. Conversely, outward bending introduced tensile strain, which slightly diminished plasmonic coupling. Notably, peak positions are not found to change across bending configurations, confirming that the enhancement mechanism is predominantly electromagnetic rather than chemical in origin. Figure~\ref{fig:flex} 6(d) shows the minimal detection limit of Rd6G (10$^{-18}$ M) under different configurations, with clearly distinguishable vibrational modes. These findings demonstrate the mechanical robustness of the Klarite SERS tape.
 
\subsection*{Nanoplastic detection on Klarite SERS tape:}

\begin{figure}[H]
\centering 
  \includegraphics[width=1.0\textwidth]{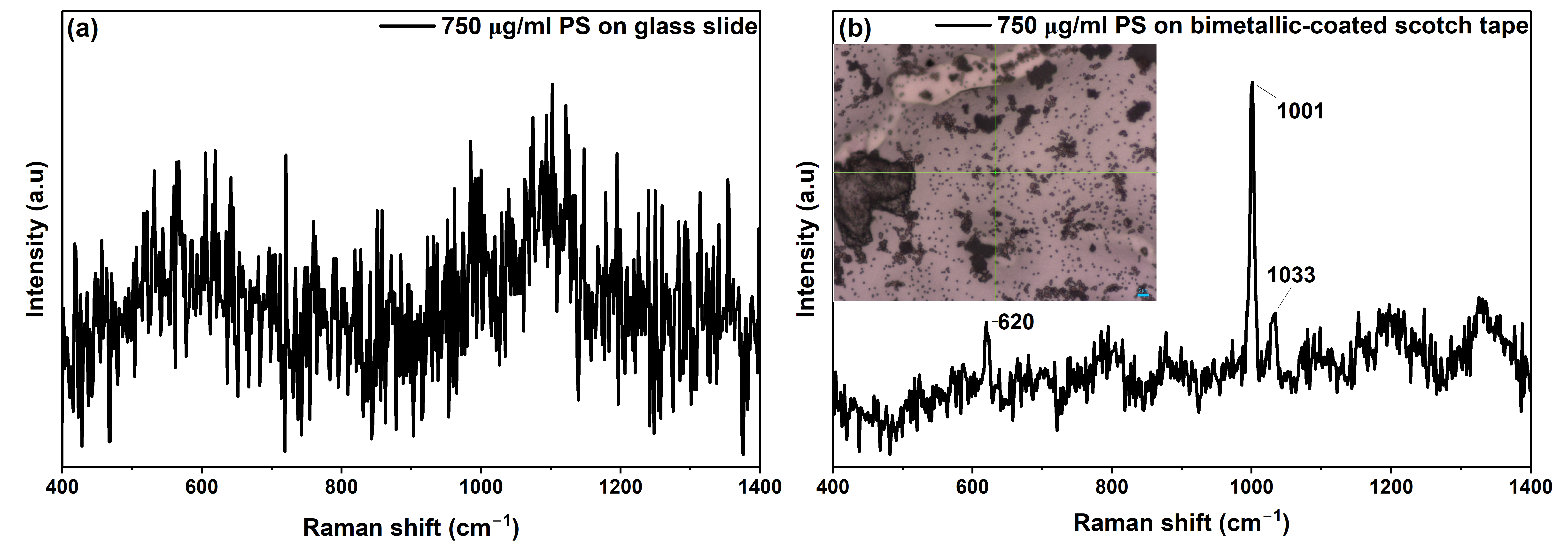}
\caption{(a) Raman spectrum of PS on bare glass slide; (b) SERS spectrum of PS on bimetallic-coated scotch tape.}
 \label{fig:s6}
\end{figure}
\begin{figure}[H]
\centering
  \includegraphics[width=0.5\textwidth]{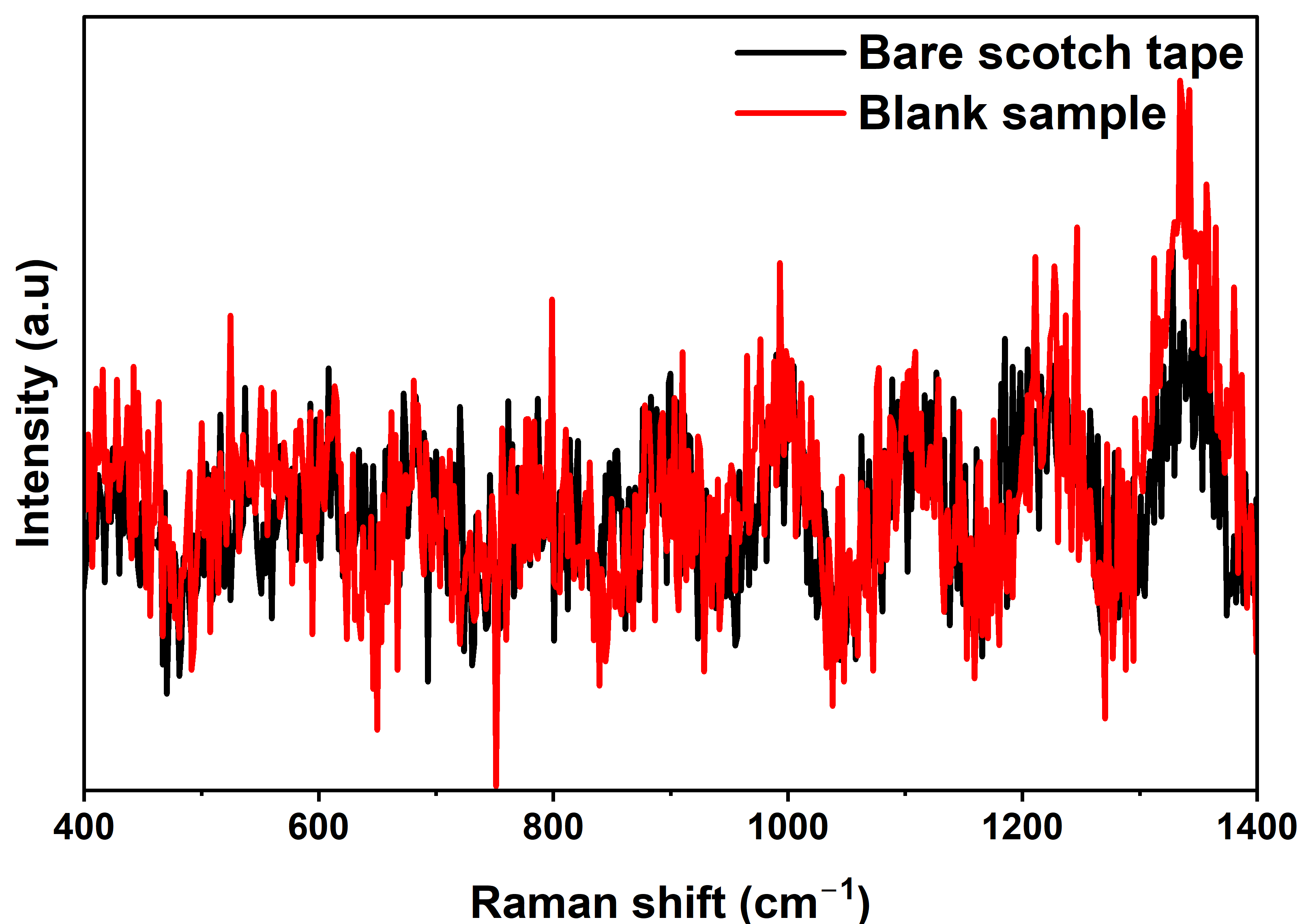}
\caption{Raman response of pristine scotch tape and blank Klarite SERS tape.}
 \label{fig:s7}
\end{figure}
Beyond dye detection, 500 nm polystyrene (PS) spheres were also examined on the fabricated Klarite SERS tape to evaluate the  practical applicability of the substrate. The experimental parameters, including the acquisition time, accumulation number, and laser power, were modified from those used for Rd6G detection in PS measurement. 

The Raman spectrum of 750 \textmu g/ml PS nanospheres was recorded on a bare glass slide and on bimetallic-coated scotch tape under identical experimental conditions to ensure that the observed peaks originated exclusively from the PS nanospheres and not from substrate interference or background noise. SERS response of the PS nanospheres (750 \textmu g/ml) was recorded under two excitation wavelengths (532 and 785 nm).

Figure~\ref{fig:s6} (a) shows the Raman spectrum of PS on glass, exhibiting weak and poorly resolved Raman peaks due to the absence of plasmonic enhancement, while Figure~\ref{fig:s6} (b) shows significantly enhanced characteristic PS peaks on bimetallic-coated scotch tape, particularly at 620, 1001, and 1033 cm$^{-1}$. Furthermore, Raman spectra recorded from bare scotch and blank Klarite SERS tape did not display the characteristic PS vibrational bands (Figure~\ref{fig:s7}). 

\begin{figure}[H]
\centering
  \includegraphics[width=0.9\textwidth]{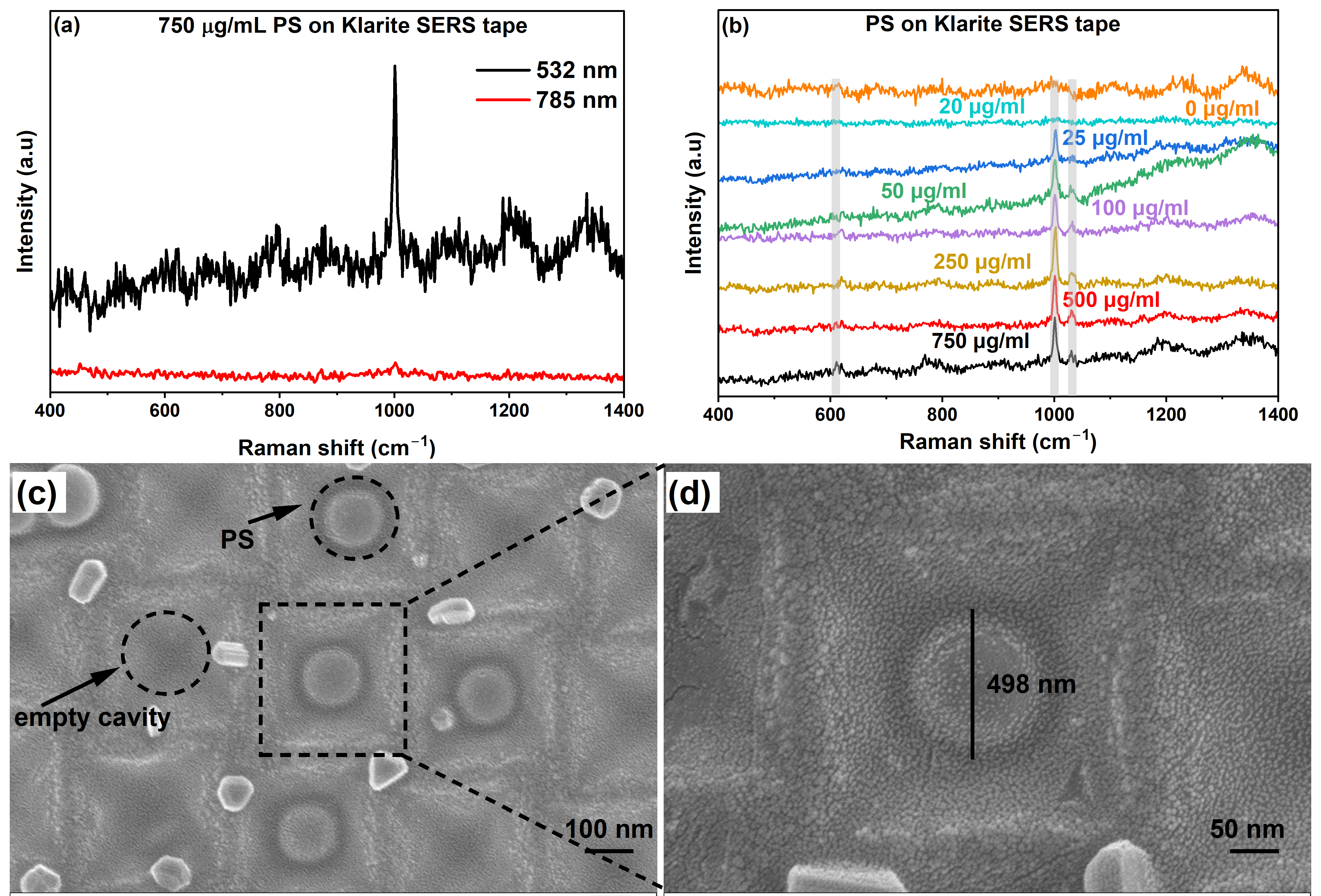}
\caption{SERS response of the PS nanospheres (750\textmu g/ml) was recorded under two excitation wavelengths (532 and 785 nm); (b) SERS spectra of PS adsorbed on Klarite SERS tape showing minimum detected concentration; (c) FESEM image of empty nanocavities and cavity filled with PS nanospheres; (d) Magnified-view of a PS nanosphere on Klarite SERS tape.}
 \label{fig:snano}
\end{figure}

Figure~\ref{fig:snano} (a), shows the that the 532 nm excitation produced significantly more intense and distinguishable characteristic Raman peaks of PS than 785 nm excitation. Two prominent PS peaks were observed at 1001 cm$^{-1}$, attributed to ring-breathing vibrations, and at 1033 cm$^{-1}$, corresponding to C--H in-plane deformation \cite{chang2024quantitative,xu2020surface,pant2025automated}. The absence of these bands confirms that the enhanced peaks observed in Figure~\ref{fig:snano} (a) arise solely from PS nanospheres rather than background contributions from the adhesive tape or metallic nanostructure. Figure~\ref{fig:snano} (b) shows the detection of PS nanospheres at different aqueous concentrations using Klarite SERS tape. At higher concentration, the peaks at 620, 1001, and 1033 cm$^{-1}$ are clearly distinguishable. As the PS concentration decreases, only the prominent peak at 1001 cm$^{-1}$ remains visible. Notably, the characteristic Raman signal of PS nanospheres remains detectable at a concentration as low as 25 \textmu g/mL, indicating a limit of detection (LOD) of 25 \textmu g/mL.

\begin{figure}[H]
\centering
  \includegraphics[width=0.85\textwidth]{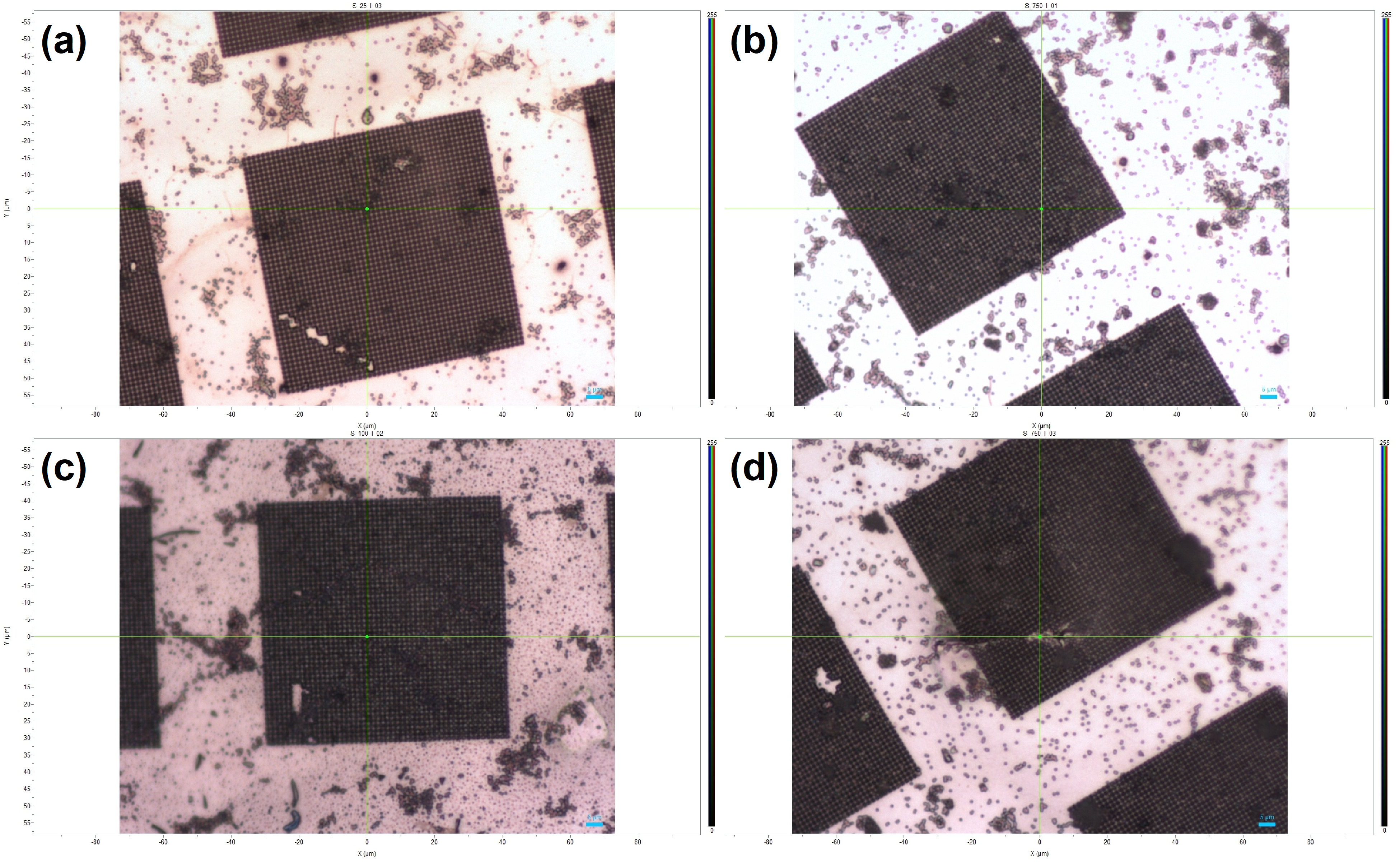}
\caption{(a-d) Raman microscopic images of Klarite SERS tape with deposited PS, locating the different locations during SERS measurements.}
 \label{fig:s8}
\end{figure}

The position of the PS nanospheres on the Klarite nanostructure is critical to determining signal strength. FESEM images [Figure~\ref{fig:snano} (c and d)] were recorded after deposition of the lowest detectable concentration (25 \textmu g/ml) to visualize the distribution of PS nanospheres on the fabricated SERS substrate. The periodic structure of Klarite enables the indexing of individual inverted pyramidal nanocavities under FESEM. Figure~\ref{fig:snano} (c) shows individual PS nanospheres located within the indexed inverted pyramidal nanocavities; however, at lower concentrations, some cavities remain empty, making it challenging to precisely position a specific PS nanosphere during micro-Raman measurements. Corresponding Raman microscopic images captured during SERS measurements are provided in Figure~\ref{fig:s8}.  The variation in signal strength is attributed to the position of the analyte on the Klarite SERS tape (inside or outside the inverted nanopyramidal cavity). The lower Raman intensity observed for PS nanospheres located outside the pyramidal nanocavity is consistent with previous reports, which attribute this behavior to reduced electric-field enhancement away from the nanocavity hotspots \cite{xu2020surface}. Figure~\ref{fig:snano} (d) shows a PS nanosphere within the inverted pyramidal nanocavity with a measured diameter of approximately 498 nm.

\begin{figure}[H]
\centering
  \includegraphics[width=0.7\textwidth]{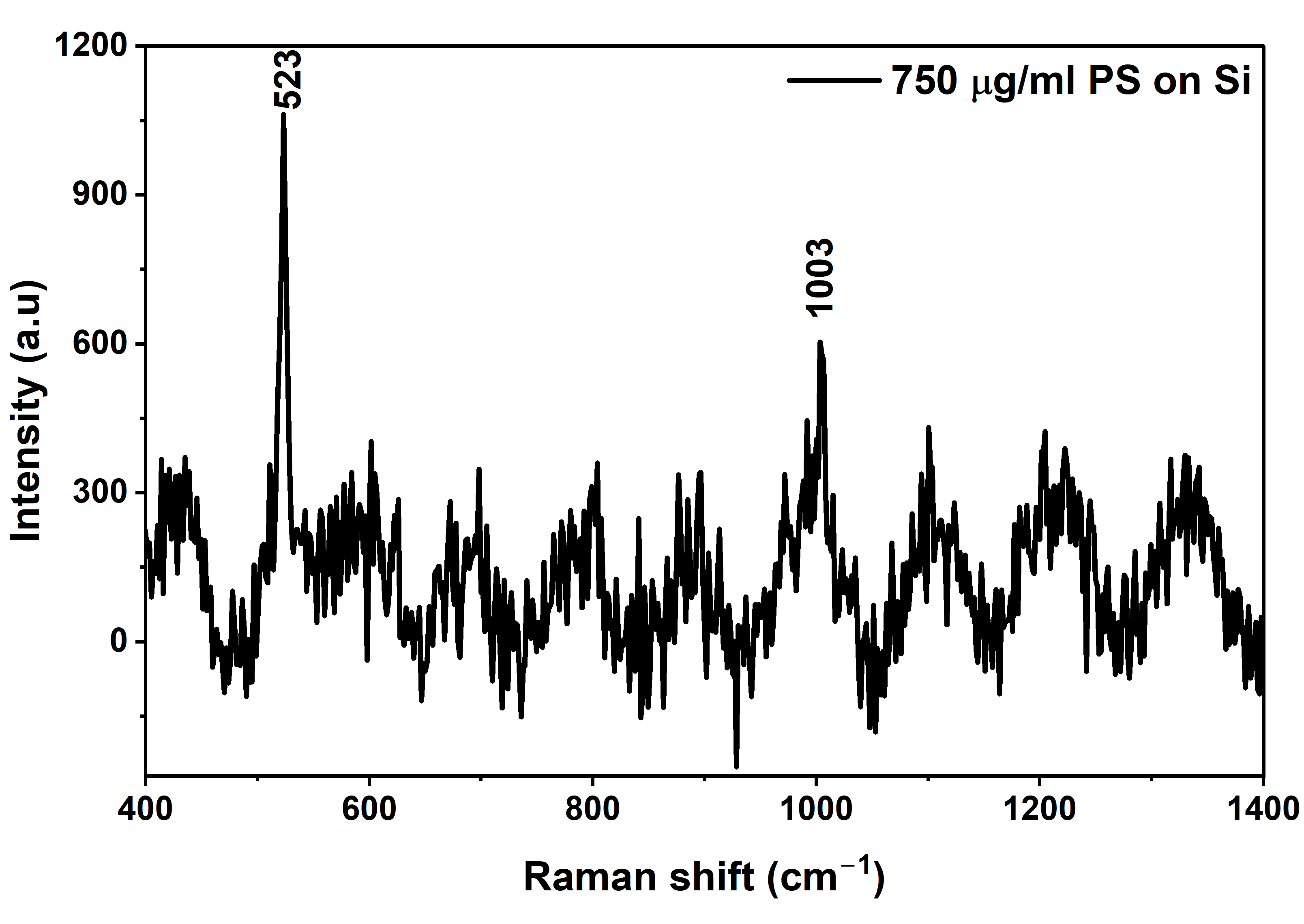}
\caption{Raman spectrum of polystyrene on bare Si substrate.}
 \label{fig:s9}
\end{figure}

The enhancement factor (EF) for PS nanospheres is quantified using equation~\ref{eq:EF}. In this study, a single PS nanosphere located within the nanocavity was measured, as confirmed by the FESEM imaging. Therefore, the number of molecules contributing to both SERS and normal Raman signals was assumed to be unity ($N_{S}$ = $N_{R}$ = 1). A Raman spectrum (Figure~\ref{fig:s9}) was collected from PS nanospheres deposited on a standard non-SERS substrate (silicon). The spectrum exhibits only a prominent peak at 1003 cm$^{-1}$ corresponding to the PS nanosphere, while the characteristic Raman spectrum of silicon dominates the signal \cite{xu2020surface}. The presence of the silicon signal is attributed to the laser spot size of the Raman spectrometer being larger than the PS particle diameter. The experimental parameters were kept constant to eliminate the influence on the measured Raman intensity. The average of the calculated EF for the 500 nm PS spheres is approximately 12.42. These findings demonstrate the practical detection capability of the fabricated Klarite SERS substrate in an aqueous environment.

A comparative summary of previously reported SERS-based detection of PS particles using various substrates is provided in Table 1 to further contextualize the performance of the present substrate. This comparison highlights that the current substrate provides a functional platform for nanoplastic analysis, combining high sensitivity with the practical advantages of a tape-based format.

\begin{table}
 \centering\onehalfspacing
 \caption{Comparative study of the detection limits for polystyrene and substrate performance among recently reported studies.}
 \begin{tabular}{p{3.5cm}p{2cm}p{2.5cm}p{2.5cm}p{2cm}}
 \hline\hline
SERS substrate	&Probe Molecule & Sensitivity of SERS (M)	& Nanoplastic size  &LOD \textmu g/mL	\\ \hline
Ag/ZnO-decorated capillary \cite{mei2026sensitive}&	Rd6G &10$^{-14}$	& 200 nm & 50 	\\ \hline
\multirow{2}{*}{AuNP tape \cite{hong2025flexible}}	&\multirow{2}{*}{4-MPY} &\multirow{2}{*}{10$^{-8}$ } &	 200 nm & 1.25 \\ 
&& & 50 \textmu m &  0.125 	 \\ \hline
AuNPs on filter \\Paper\cite{biswas2025towards}	&-	&& 200 nm &  0.57 	\\ \hline
AuNPs@V-shaped AAO\cite{liu2022v}	&-	&& 1-5 \textmu m &  	 \\ \hline
AuNSs@Ag@AAO\cite{le2021nanostructured}	&-	&& 400 nm &  50  \\ \hline
AuNP@Cu NPoF\cite{pant2025automated}	&Rd6G &1.6 $ \times $ 10$^{-9}$ 	& 100 nm &  1 	\\ \hline
Klarite SERS tape [This work]	&Rd6G &10$^{-18}$ &	500 nm &  25 	\\ \hline
 \end{tabular}
 \label{tab:results}
\end{table}

\subsection*{Numerical Electromagnetic Simulation:}
\begin{figure}[H]
\centering
  \includegraphics[width=1.0\textwidth]{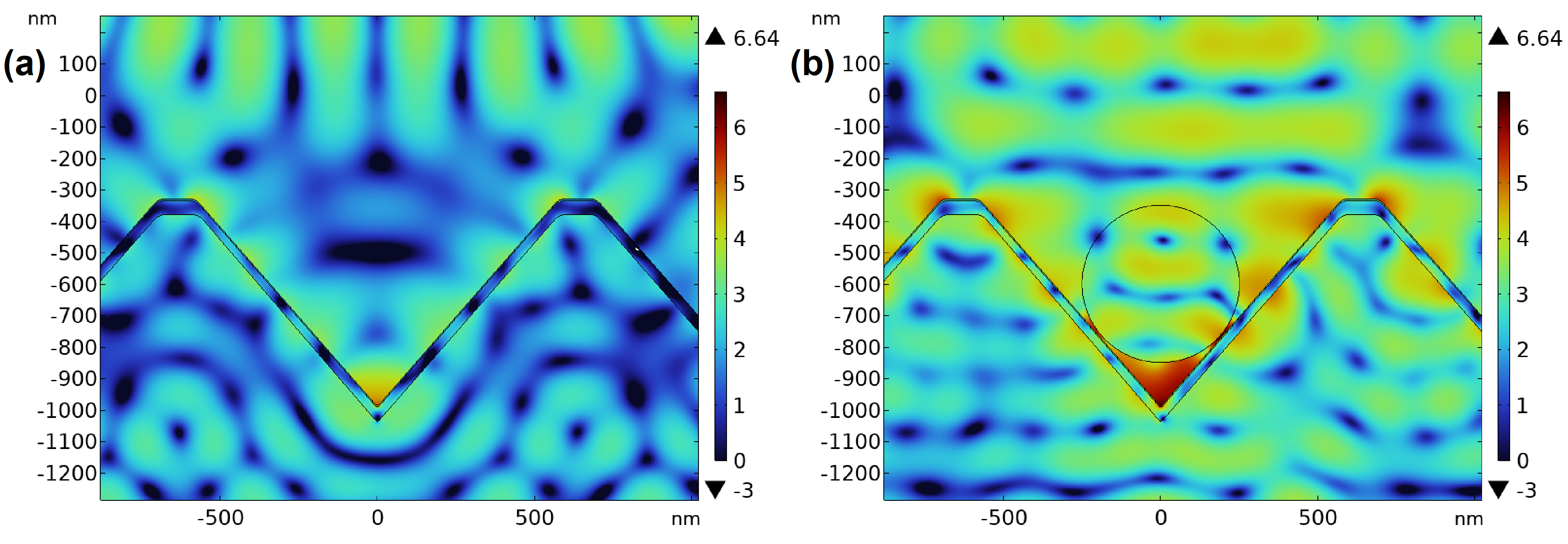}
\caption{Calculated electromagnetic enhancement distribution of the pyramidal SERS substrate (a) without and (b) with a 500 nm PS nanosphere under 532 nm excitation. The maps show $\log_{10} [(|E|/|E_0 | )^4 ]$. Introducing the PS nanosphere redistributes the cavity-supported near field, producing a pronounced hotspot in the region between the particle and the cavity apex. Both panels are displayed using the same color scale.}
 \label{fig:plastic}
\end{figure}

The numerical simulations were performed using COMSOL Multiphysics to elucidate the electromagnetic enhancement mechanism at an excitation wavelength of 532 nm. The electromagnetic enhancement distribution is presented as $\log_{10} [(|E|/|E_0 | )^4 ]$. For the bare bimetallic inverted pyramidal cavity, the enhanced field is predominantly confined near the sharp bottom apex, indicating that the geometrical singularity of the cavity is the principal hotspot-forming region (Figure~\ref{fig:plastic} a). After introducing a 500 nm PS nanosphere, the near-field distribution is substantially modified, and a more intense hotspot develops in the narrow region between the lower surface of the particle and the cavity apex (Figure~\ref{fig:plastic} b). The enhanced field also extends around the lower portion of the nanosphere and along the adjacent cavity walls, producing greater spatial overlap between the particle and the SERS-active electromagnetic field. This redistribution arises from the higher refractive index of PS relative to the surrounding air, which perturbs the local dielectric environment and modifies the cavity-supported plasmonic mode. 

The resulting distribution is consistent with electromagnetic coupling between the field scattered by the PS nanosphere and the localized plasmonic near field of the inverted cavity. Thus, under 532 nm excitation, the particle-in-cavity configuration strengthens and spatially extends the hotspot toward the PS nanosphere, thereby providing more favorable electromagnetic conditions to enhance its Raman response.

\section{Conclusion}

In conclusion, we have successfully fabricated a flexible and high-performance Klarite SERS tape by replicating well-ordered inverted pyramidal nanocavities onto a flexible Scotch tape (adhesive polymer substrate). Due to the high SERS activity of Ag, the chemical inertness of Au, and strong field confinement in inverted nanocavities, the Klarite SERS tape exhibits good stability, sensitivity, reproducibility, and homogeneity. FESEM and AFM analyses confirmed the precision of the replication process, forming a well-defined, periodically ordered array of inverted pyramidal nanocavities with sharp apexes and a consistent height profile over large areas. The wettability studies demonstrated that nanoscale structuring and surface modification significantly influence liquid-solid interactions, thereby facilitating analyte concentration in hotspots. The SERS performance of Klarite SERS tape exhibited excellent SERS activity, achieving an ultra-sensitive limit of detection (LOD) of 7.42$ \times $10$^{-18}$ M for Rhodamine 6G with a calculated analytical enhancement factor (EF) of approximately 9.8$ \times $10$^{13}$. Furthermore, the substrate demonstrated quantitative sensing capability, with a wide linear detection range (10$^{-3}$ M - 10$^{-18}$ M) and strong calibration reliability (R$_{2}$ = 0.98). Bending experiments under inward and outward configurations demonstrated its mechanical flexibility without compromising spectral integrity. The enhanced response under compressive strain further confirmed the dominant electromagnetic enhancement mechanism arising from nanogap modulation. Finite-element simulations using COMSOL Multiphysics corroborated this mechanism, revealing strong field confinement at the cavity apex, which is further intensified within the nanogap formed between the polystyrene nanosphere and the inverted cavity. Finally, the practical applicability of Klarite SERS tape was further validated by detecting 500 nm polystyrene nanospheres, achieving a detection limit of 25 \textmu g/mL. Overall, the fabricated Klarite SERS tape integrates structural precision, mechanical flexibility, high sensitivity, and practical applicability within a simple tape-based platform. This approach offers a scalable, user-friendly pathway for on-site detection of chemicals and nanoplastics, expanding the potential of flexible SERS substrates for environmental monitoring and real-world analytical applications.

\section*{CRediT authorship contribution statement}

Kirti Singh: Conceptualization, Data curation, Formal analysis, Visualizations, Writing--original draft; Riya Rojra: Data collection, Formal analysis; Anindita Das: Fabrication, Numerical Simulations, Writing--original draft; Rakesh S. Moirangthem: Conceptualization, Supervision, Methodology, Writing-review \& editing; P. M. Sarun: Supervision, Validation, Data analysis, Resources and Writing-Review editing.

\section*{Declaration of competing interest}
The authors declare that they have no known competing financial interests or personal relationships that could have appeared to influence the work reported in this paper.

\section*{Acknowledgement}

Kirti Singh (21DR0076) acknowledges the Indian Institute of Technology (Indian School of Mines), Dhanbad, for providing Senior Research Fellowships (SRFs). 

\section*{Data availability}

Data will be made available on reasonable request.

\newpage

\end{document}